\documentclass[twocolumn,twocolappendix]{aastex631}

\usepackage{graphicx}
\usepackage{longtable}
\usepackage{amsmath}
\usepackage{mathrsfs}
\usepackage{threeparttable}

\received{}
\revised{}
\accepted{}
\submitjournal{ApJ}

\begin{document}
%\title{New Approaches to the Astrometric Reference Frame at the Galactic Center: A Leap Forward in Measuring the Precession of Stellar Orbits around a Supermassive Black Hole}
%Improvement in Astrometric Reference Frame and Cross-Epoch Alignment of the Galactic Center stars \\
\title{A New Astrometric Reference Frame for Measuring Precession of Stellar Orbits Around the Supermassive Black Hole at the Galactic Center:  Leveraging the 
Strengths of W. M. Keck Observatory Adaptive Optics, Hubble Space Telescope, and GAIA
}
\shorttitle{A New GC Astrometric Reference Frame}

\correspondingauthor{Shoko Sakai}
\email{shoko@astro.ucla.edu}

\author[0000-0001-5972-663X]{Shoko Sakai}
\affil{UCLA Department of Physics and Astronomy, Los Angeles, CA 90095-1547, USA}

\author[0009-0002-2757-4138]{Maxwell A. Kroft}
\affil{UCLA Department of Physics and Astronomy, Los Angeles, CA 90095-1547, USA}
%\affil{Department of Astronomy, University of Wisconsin--Madison, 475 N. Charter Street, Madison, WI, 53706, USA}

\author[0009-0000-7650-7164]{Asad Ukani}
\affil{UCLA Department of Physics and Astronomy, Los Angeles, CA 90095-1547, USA}

\author[0000-0003-3230-5055]{Andrea Ghez}
\affil{UCLA Department of Physics and Astronomy, Los Angeles, CA 90095-1547, USA}

\author[0000-0003-2874-1196]{Matthew W. Hosek Jr.}
\altaffiliation{Brinson Prize Fellow}
\affil{UCLA Department of Physics and Astronomy, Los Angeles, CA 90095-1547, USA}

\author[0000-0001-7003-0588]{Rebecca Lewis-Merrill}
\affil{UCLA Department of Physics and Astronomy, Los Angeles, CA 90095-1547, USA}

\author[0000-0001-9554-6062]{Tuan Do}
\affil{UCLA Department of Physics and Astronomy, Los Angeles, CA 90095-1547, USA}

\author[0000-0002-3038-3896]{Zhuo Chen}
\affil{UCLA Department of Physics and Astronomy, Los Angeles, CA 90095-1547, USA}

\author[0000-0002-2836-117X]{Abbimat Gautam}
\affil{UCLA Department of Physics and Astronomy, Los Angeles, CA 90095-1547, USA}

\author[0009-0004-0026-7757]{Zoe Haggard}
\affil{UCLA Department of Physics and Astronomy, Los Angeles, CA 90095-1547, USA}

\author[0000-0003-2400-7322]{Kelly Kosmo-O'Neil}
\affil{UCLA Department of Physics and Astronomy, Los Angeles, CA 90095-1547, USA}

\author{Gregory Martinez}
\affil{UCLA Department of Physics and Astronomy, Los Angeles, CA 90095-1547, USA}

\author[0000-0001-9611-0009]{Jessica Lu}
\affil{Department of Astronomy, 501 Campbell Hall, University of California, Berkeley, CA, 94720}

\author{Eric Becklin}
\affil{UCLA Department of Physics and Astronomy, Los Angeles, CA 90095-1547, USA}

\author[0000-0002-6753-2066]{Mark R. Morris}
\affil{UCLA Department of Physics and Astronomy, Los Angeles, CA 90095-1547, USA}

\author{Keith Matthews}
\affil{Astrophysics, California Institute of Technology, MC 249-17, Pasadena, CA 91125, USA}

\begin{abstract}
Recent measurements of stellar orbits around the Milky Way's supermassive black hole at the Galactic Center have facilitated a broad range of new scientific investigations.
In particular, observations of the short-period star S0-2 have enabled precise estimates of the central supermassive black hole's mass, and measurements of general relativistic effects induced by its gravitational field.
However, a significant source of systematic uncertainty arises from the Sgr A*-rest reference frame, which relies on seven masers with positions and velocities derived from multi-epoch radio observations.
Using updated maser radio proper motion measurements, as well as improved methods for measuring mosaicked NIR images using a GAIA-based starlist, we have constructed a new astrometric reference frame that is now stable to within 0.013 mas yr$^{-1}$ and 0.016 mas yr$^{-1}$ in proper motion in the X and Y directions, respectively. The proper motion uncertainties have fallen below 0.2 mas yr$^{-1}$, the precision required to detect the relativistic precession of the orbit of S0-2.  Furthermore, the values of biases and variances measured by the jackknife method do not vary much across the NIRC2 field of view, leading to a much more spatially uniform reference frame.
\end{abstract}

\section{Introduction}
The presence of a supermassive black hole (SMBH) at the center of the Milky Way Galaxy was made evident from the orbital motions of stars surrounding Sgr A* \citep{Eckart1996,Ghez:1998id,Ghez:2003bka,Genzel2003,Schodel:2002ka}. 
More recently, the effect of General Relativity (GR) on the orbit of the star S0-2 as it reached its closest approach to the black hole was measured \citep{Do2019,2018GRAVITY}, as well as the limit of extended dark mass surrounding the SMBH \citep{Do2019,GRAVITY2020,GRAVITY2022}.

Each new scientific advance requires significantly improved precision. While random uncertainties have been reduced, it has become clear that the limiting uncertainties are now largely systematic. In particular, the ultimate precision of stellar kinematic measurements are becoming dominated by systematic uncertainties in the astrometric reference frame \citep{Yelda:2010ig,Sakai_2019}.  
The reference frame is a coordinate system that is defined by a set of stars that have known proper motion measurements \citep{Ghez:2005ck,Yelda:2010ig,Plewa2015,Sakai_2019}.  We use SiO masers as anchor points in establishing the reference frame.  These masers are bright in the radio and the infrared (IR) and have positions and proper motion values measured precisely by radio observations \citep{Reid2003,Reid2007,Darling2023}.  
Unfortunately, there are no masers within the 10" by 10" central field of view of the IR observation (hereafter referrred to as central-10") that is used for monitoring the stellar orbits closest to the SMBH \citep{Ghez_2026}.  We therefore assembled a wider mosaic of Keck IR images, which encompasses several masers.  The positions and proper motions of masers are measured relative to Sgr A* and they serve as reference stars to construct a reference frame for the IR images in which Sgr A* is at rest. The positions and proper motions of all the stars that fall within the field of view of the central observations can then be more accurately determined. %measured.  
These stars are referred to as the ``secondary astrometric reference stars" that can be used to transform the central IR observations into the Sgr A*-rest reference frame. In other words, these secondary reference stars are the bridge that connects the central IR observations to the radio-based Sgr A*-rest reference frame, which can only be defined over the larger mosaicked field. 

One of the motivations for refining the reference frame has been to measure the general relativistic precession of stellar orbits near the Galactic center, which requires an accuracy better than
0.2 mas/yr \citep{Weinberg2005}.
This paper is an update to \cite{Sakai_2019}, which reported the ``2017 Galactic center reference frame" that was used to measure the GR effects of the SMBH on the star S0-2 \citep{Do2019,Jia:2019}.   Several improvements have been made to the reference frame construction since then.   Section~\ref{section:data} presents new IR data obtained since the work of \cite{Sakai_2019} along with the existing IR data used in that work.   Section~\ref{section:methods} describes the methodology used to construct the new astrometric reference frame, which we will refer to as the ``2022 Galactic Center reference frame".   Section~\ref{section:catalog} presents the final astrometric standard star catalog and compares it with the earlier reference frame.  Finally, 
Section~\ref{section:discussion} applies the new astrometric standards to the cross-epoch alignment of the narrow-band central 10" field and assesses the improvements in the systematic uncertainties in the reference frame used to measure the precession of S0-2 presented in \cite{Ghez_2026}.

\section{Data}
\label{section:data}

The inferred stellar orbits around the Galactic Center (GC) SMBH are based on the coordinate system defined by a set of seven stellar masers that are bright in both the IR and radio: IRS7, IRS9, IRS10EE, IRS12N, IRS15NE, IRS17 and IRS28.  
In this coordinate system, Sgr A* is at rest at the position (0,0) in the sky.  
In this work, this reference frame is constructed based on the following three types of data: (1) IR images containing the masers (described below), (2) an astrometric catalog built on measurements of stellar positions from Gaia combined with those from the Hubble Space Telescope measurements \citep{Hosek2025_HST_GAIA}, and (3) radio measurements of the masers's proper motions \citep{Darling2023}.

\begin{figure}
    \centering
    \includegraphics[width=3in]{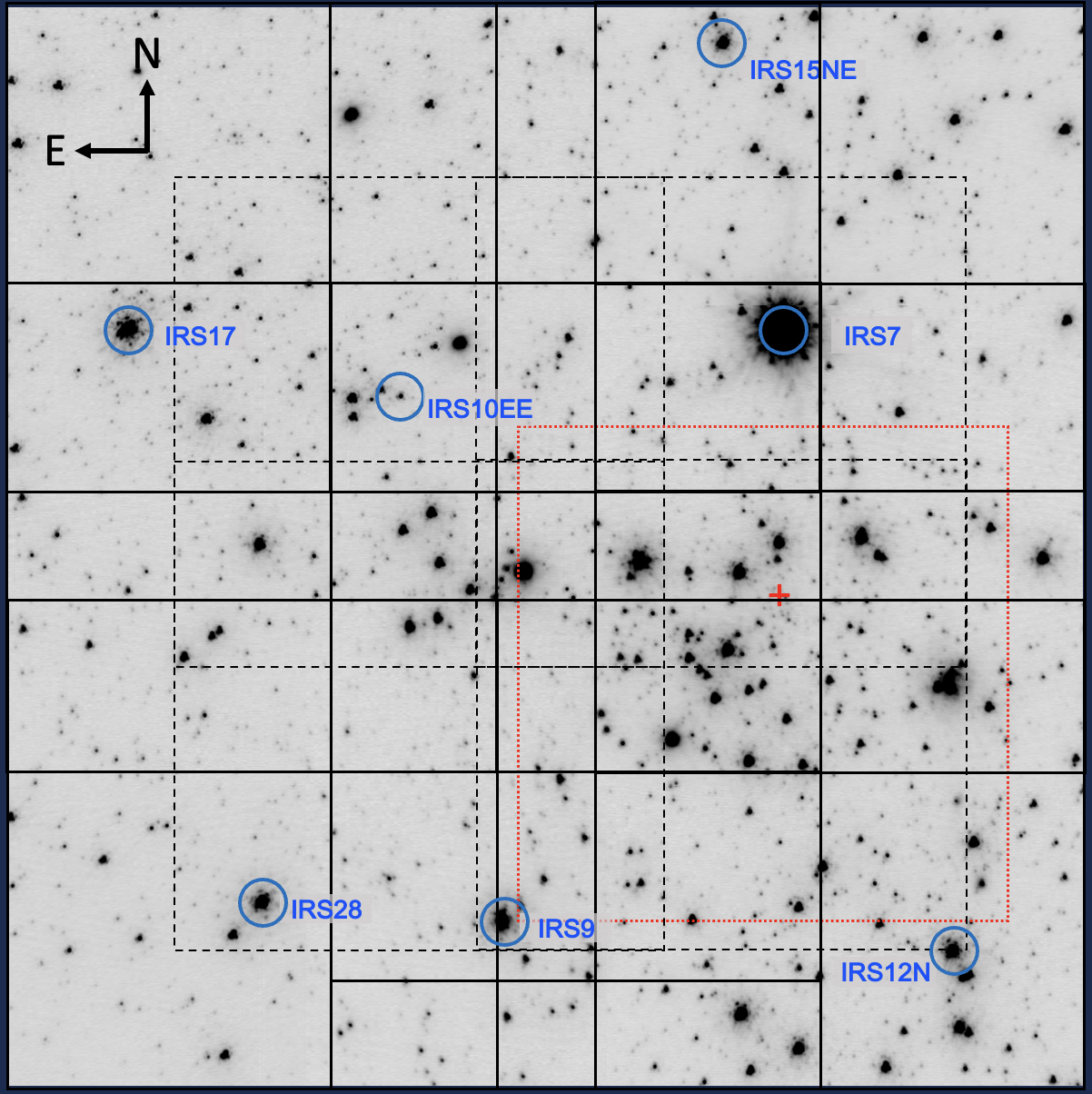}
    \caption{A mosaic image showing the maser positions.   Adapted from \cite{Sakai_2019}.  The 3x3 mosaic comprise the entire 22" x 22" field of view while the 2x2 mosaic cover the 17"x17" area indicated by the dashed box. The red dotted box corresponds to the 10" x 10" region observed annually for monitoring the stellar orbits. The red cross represents the position of Sgr A*.
    }
    \label{fig:maser_mosaic}
\end{figure}

The IR data used in this work consists of both new and previously-existing measurements.   The new data set includes five additional years (2018-2022) of IR observations of masers within the central 22"x22" (see Figure~\ref{fig:maser_mosaic}), using the  same procedures used by \cite{Sakai_2019}.   In summary, IR observations of SiO masers and secondary astrometric standard stars in the Galactic Center region were obtained using the laser guide-star adaptive optics (LGSAO; \cite{vanDam2006,Wizinowich2006}) facility on the Keck II telescope at the W. M. Keck Observatory. The images were obtained with a near-infrared facility imager, NIRC2 \citep{Matthews:1994}, through the $K$p ($\lambda_0$ = 2.12 µm, $\Delta \lambda$ = 0.35 µm) bandpass. The camera has 1024 × 1024 pixels, covering a 10"x10" field of view with a plate scale of 9.952 mas per pixel \citep{Yelda:2010ig}.  
The star USNO 0600-28577051, which is offset by 9.4”E and 69.5”N from Sgr A*, served as the tip-tilt star for LGSAO observations. 
Most of the maser observations were performed with the telescope position angle set to zero, accurate to a tenth of a degree. The integration time for each exposure of the Galactic Center maser fields was 0.181s for most observations; the choice of 0.181-second exposures avoided saturating the bright maser stars.  Multiple pointings to cover the field of view and to average over distortions were obtained.  Three dither patterns were used: (1) a 3x3 grid using the NIRC2 command \verb|bxy9 6 6 n=18|, covering 22" x 22", (2) a 2x2 grid using the command \verb|bxy4 3 3 n=18|, covering 14" x 14", and (3) pointings centered on specific masers.

The images are processed using the same techniques as in \citep{Sakai_2019} with one exception.  As before, each image is calibrated using standard methods, and the images for each pointing are combined.  Stars are identified and characterized using StarFinder \citep{Diolaiti:2000tz}.  This process results in a starlist for each pointing.  New to the analysis presented in this paper is that we trim out all stars that fall within 50 pixels from the edge of the combined image. These NIRC2 ``edges" are the areas most affected by the wavefront errors (see Appendix A of \cite{Gautam2024_binary_fraction}).  This work also incorporates the IR data from 2005 to 2017 presented in \cite{Sakai_2019}, along with additional measurements not reported from the earlier observing runs.  The same new trimming is applied to the previously existing starlists.

Table~\ref{table:maser_data} presents the 18 years (one mosaicked observation per year) of maser data used in the construction of our new astrometric reference frame. 
As shown in Table~\ref{table:maser_data}, the number of exposures per dither position and the number of pointings have increased over the years, increasing the number of stars detected and, in turn, the number of sufficiently well measured secondary astrometric standard stars.

%##  FIGURE 1 ########################
%on my laptop - powerpoint 
%/users/shokosakai/Research/Mypapers/Refframe2026/plots/Figure1

%%############## TABLE 1 ###############
% codes used to calculate numbers in this table in /local/Data/
\begin{deluxetable*}{lcccccccc}
\tabletypesize{\scriptsize}
%\tablewidth{0pt}
\tablecaption{Summary of Infrared Maser Mosaic Images \label{table:obs}}
\tablehead{
  \colhead{Date} & 
  \colhead{$t_{exp,i}$ x Co-Add} & 
  \colhead{$N_{exp}$\tablenotemark{a}} & 
  \colhead{$N_{pointings}$\tablenotemark{b}} & 
  \colhead{$K^{\prime}_{\mbox{lim}}$\tablenotemark{c}} & 
  \colhead{FWHM\tablenotemark{d}} & 
  \colhead{Strehl\tablenotemark{e}} & 
  \colhead{$N_{stars}$\tablenotemark{f}} & 
  \colhead{$\sigma_{pos}$\tablenotemark{g}} \\ 
  \colhead{(UT)} & 
  \colhead{(s)} & 
  \colhead{per dither position} & 
  \colhead{}&
  \colhead{(mag)} & 
  \colhead{(mas)} & 
  \colhead{} & 
  \colhead{} & 
  \colhead{(mas)} \\
}
\startdata
2005 Jun 30 & 0.181 x 60 & 2 (3x3) & 9 & 15.17 & 60 & 0.32 & 1057 & 1.18 \\
2006 May 3  & 0.181 x 60 & 3 (3x3) & 9 & 15.57 & 61 & 0.28 & 1162 & 1.12 \\
2007 Aug 12 & 0.181 x 60 & 3 (3x3) & 9 & 15.66 & 57 & 0.29 & 1370 & 1.00 \\
2008 May 15 & 0.181 x 60 & 3 (3x3) & 9 & 15.91 & 54 & 0.35 & 1723 & 0.91 \\
2009 Jun 28 & 0.181 x 120 & 9 (3x3) & 9 & 16.10 & 64 & 0.26 & 2118 & 0.95 \\
2010 May 4 & 0.181 x 10 & 18 (3x3) & 9 & 15.51 & 68 & 0.25 & 1022 & 1.17 \\
2011 July 20 & 0.181 x 60 & 6 (3x3) + 3 (3x3 at PA90)$\tablenotemark{*}$ & 13  & 15.88 & 63 & 0.27 & 1972 & 1.29 \\
2012 May 15 & 0.181 x 60  & 6 (3x3) + 3 (2x2) &   16 & 15.80 & 56 & 0.34 & 2411 & 1.01 \\
            &             &  + 3 (centered on 7 masers)$\tablenotemark{*}$ & & & & & \\
2013 Jul 2 & 0.181 x 120 & 18 (3x3) + 4 (2x2) & 13  & 16.10 & 59 & 0.31 & 2541 & 0.82 \\
2014 May 20 & 0.181 x 120 & 18 (3x3) + 3 (2x2) & 13  & 16.13 & 66 & 0.24 & 2404 & 0.95 \\
2015 Jul 10 & 0.181 x 120 & 18 (3x3) + 3 (2x2) & 13  & 16.45 & 64 & 0.29 & 2996 & 0.90 \\
2016 May 15  & 0.181 x 120 & 18 (3x3) + 3 (2x2) & 13  & 15.96 & 79 & 0.20 & 2193 & 0.99 \\
2017 May 5   & 0.181 x 120 & 18 (3x3) + 18 (2x2) & 13  & 16.49 & 59 & 0.33 & 2962 & 0.85 \\
2018 Aug 7 \& 30 & 0.181 x 120 & 18 (3x3)$\tablenotemark{*}$ + 18 (2x2)$\tablenotemark{*}$ &  13 & 16.26 & 67 & 0.28 & 2579 & 0.94 \\
2019 Aug 19 & 0.181 x 120 & 18 (3x3)$\tablenotemark{*}$ + 18 (2x2)$\tablenotemark{*}$ & 13 & 16.20 & 65 & 0.31 & 2264 & 1.11 \\ 
2020 Aug 1, 7, \& 9 & 0.181 x 120 & 18 (3x3)$\tablenotemark{*}$ + 18 (2x2)$\tablenotemark{*}$ &  13 & 16.07 & 66 & 0.30 & 2545 & 0.98 \\
2021 May 15 \& 18 & 0.181 x 120 & 18 (3x3)$\tablenotemark{*}$ + 9 (2x2)$\tablenotemark{*}$&  14 & 16.48   & 66 & 0.15 & 2668 & 1.03 \\
 &  &   + 18 (centered on IRS12)$\tablenotemark{*}$ & & & & & \\
2022 Jul 29, Aug3 \& 14 & 0.181 x 120 &  18 (3x3)$\tablenotemark{*}$ + 18 (2x2)$\tablenotemark{*}$ & 20 &  16.29  & 81 & 0.24 & 2716 & 1.02  \\
 &   &  + 18 (centered on IRS9,IRS10EE,$\tablenotemark{*}$ & & & & & \\
    &   &  + IRS12N,IRS15NE,IRS28)$\tablenotemark{*}$ &  & & & & & \\
\enddata
\tablenotetext{a}{Number of exposures per dither position. The dither pattern is indicated in brackets.}
\tablenotetext{b}{Total number of pointings for each year of observation.}
\tablenotetext{c}{$K^{\prime}_{\mbox{lim}}$ is the magnitude at which the cumulative distribution function of the observed $K^{\prime}$ magnitudes reaches 90\% of the total sample size.}
\tablenotetext{d}{Mean FWHM of stars detected in each epoch.}
\tablenotetext{e}{Mean Strehl ratio of stars detected in each epoch.}
\tablenotetext{f}{Number of stars detected in each epoch.}
\tablenotetext{g}{Mean total astrometric measurement error.}
\tablenotetext{*}{Maser data which had not been used in previous GCOI analyses.}
\tablecaption{K'$_{lim}$ needs a figure caption.}
\label{table:maser_data}
\end{deluxetable*}

\section{Methods}

\label{section:methods}

In this section, we describe the method used for constructing  a reference frame in which SgrA* is at rest and at the origin (i.e., the SgrA*-rest reference frame) and an associated proper motion catalog of astrometric standards.  Figure~\ref{fig:refframe_flowchart} depicts the major steps in this process.  While this framework follows \cite{Sakai_2019}, significant improvements in each of the three steps have been made.

\subsection{Construction of the IR SgrA*-rest Reference Frame}
\label{section:construction_ref_frame}

\begin{figure*}
    \centering
    \includegraphics[width=6in]{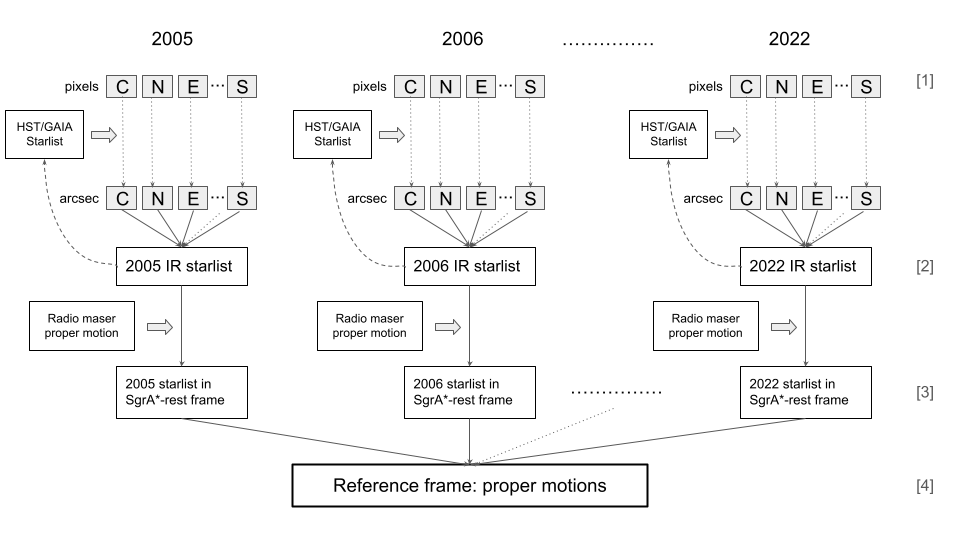}
    \caption{A flowchart showing the processes taken to create the SgrA*-rest reference frame for the GC orbit study.  The letters in the boxes at the top two rows refer to the positions of NIRC2 images: Central, North, South, East, etc.
    }
    \label{fig:refframe_flowchart}
\end{figure*}
%on urania: Research/Papers/refframe2023
%google slide:  https://docs.google.com/presentation/d/1o8arXPALIEEHiqHi9MouegaNgSzqs0vKp3ubpMwhPZ4/edit#slide=id.g28900013595_1_5

The first major step is to create annual master starlists.   Each year, we have obtained up to 20 overlapping pointings (fields of view) of NIRC2 images covering a total of $\sim$22 arcseconds on the side.  Each of these pointings is associated with a starlist, which is in camera coordinates and described in Section~\ref{section:data} (row [1] in Figure~\ref{fig:refframe_flowchart}).   The advent of Gaia offers us a new and improved approach to combining these starlists.  Because all of the Gaia astrometric standards are outside the field of view of our measurements, it was necessary to combine the Gaia catalog with HST measurements to create an IR HST/Gaia Proper Motion Catalog for Galactic Center sources \citep{Hosek2025_HST_GAIA}.
We used a subset of stars in this catalog to combine the higher angular resolution measurements from this study.  To be in this subset of HST/Gaia stars, a source from the \cite{Hosek2025_HST_GAIA} catalog must be one of the of “secondary astrometric standards” in \cite{Sakai_2019}.
%also be identified as a “secondary astrometric standard” in previous versions of the AO maser mosaic. 
Additionally, the predicted position of an HST/Gaia source must be consistent with the AO position within 0.05$''$ at a common epoch (chosen to be 2015.5, approximately the average reference epoch across the AO and HST/Gaia proper motions). 
A total of 743 HST/Gaia stars are selected in this manner for the mosaicking process. This approach takes advantage of the higher spatial resolution and longer time baseline of the AO observations to eliminate sources with HST astrometry that could be compromised by stellar confusion or accelerating motion.  Finally, the use of the HST/Gaia starlist instead of the NIRC2-based starlist also avoids the uncertainties that stem from NIRC2 optical distortion, eliminating one significant source of error.  

Another modification in the mosaicking process is the order of the transformation used.  Previously, we used a third-order polynomial for mosaicking the individual starlists (in pixels) into a combined master starlist (in arcsec).  Given the use of the HST/Gaia catalog, we retested the optimal polynomial order using the F-test.  Based on these tests, we decided to use a first-order transformation for the 2005-2014 data and a full second-order transformation  for 2015 and later.

The second step is to transform each annual master starlist (now in arcseconds) to the Sgr A*-rest reference frame, by minimizing the difference in the positions of seven masers in the IR and radio for each epoch (row [2] to [3] in Figure~\ref{fig:refframe_flowchart}).   
%The stellar orbit measurements using the Keck NIRC2 data currently depend heavily on the precision of the seven maser kinematics estimated using the VLA radio observations.   
The motion of the masers is reported as a simple constant velocity model: $x(t) = x_0 + v_x (t - t_0)$ and $y(t) = y_0 + v_y(t -t_0)$, where $t_0$ is the mean time of the observations, weighted by the positional uncertainties. 
The radio proper motions used in the \cite{Sakai_2019} reference frame (``2017 Reference Frame")  were based on six VLA observations taken between 1996 and 2014 (Reid, 2018, private communication, hereafter Reid2018).  In this work, we now utilize the radio data from \cite{Darling2023}, which is based on a reanalysis of the data from Reid2018 and incorporates two additional epochs of VLA observations in 2020 and 2021. Extending the time baseline by seven years has two immediate benefits. First, it improves the precision of the maser kinematic models; the median of the new proper motion uncertainties are 0.021 mas/yr and 0.033 mas/yr in RA and DEC, respectively, which are a factor of ~two lower than the values from Reid2018.  Second, the new  $t_0$ values are closer to the current $t_0$ of the IR data, which reduces the uncertainties propagated forward in time.  These improvements are key, since the uncertainties in orbital parameters based on the earlier reference frame were dominated by those in the radio kinematic models \citep{Sakai_2019,Do2019}.

\subsection{Kinematic Modeling of Secondary Astrometric Standards}
\label{section:kinematic_modeling}
The starlists for 18 epochs (2005-2022) now transformed to the SgrA*-rest reference frame (fourth row in Figure~\ref{fig:refframe_flowchart}) are combined to measure the proper motions for secondary astrometric standard stars in the Sgr-A* rest frame. 

%\subsection{Secondary Astrometric Standard Stars for the Galactic Center Orbit Study}

In the maser mosaic data, we detected proper motions for 1847 stars in the roughly 22"x22" field of view.  Out of these stars, 1106 are selected as the secondary astrometric standard stars, which must satisfy the following criteria (i.e., similar to \cite{Sakai_2019}):
(1) the reduced chi-squared values in the velocity fits must be less than 1.75 times the average of $X$ and $Y$ chi-squares.  This value is estimated to be 25.6 for the reference frame presented here;  
(2) the velocity uncertainties must be less than 1.75 times the average of $X$ and $Y$ velocity uncertainties.  For this reference frame, this value is estimated to be 0.14 mas/yr; 
(3) the star must be detected in at least 12 epochs; and
(4) the velocities in either the $X$ or $Y$ direction must be less than 10 mas/yr.  

In the past, modeling the secondary astrometric standard stars with first-order kinematics has worked well for the GC orbit studies. However, all stars in the GC are under the influence of the gravitational potential from the SMBH, and thus have inward radial accelerations. The true positions of the stars will deviate increasingly from the first-order predictions as a function of time squared. Now that the Galactic Center Orbits initiative (GCOI) is comprised of data spanning nearly 30 years, the deviations are expected to impact significantly the multi-epoch image alignment process. 
Although the secondary astrometric standard stars are selected based on their small $\chi^2$ values in the velocity fits (on the assumption that small $\chi^2$ corresponds to a negligible amount of acceleration measurements), ignoring small inward radial accelerations across all secondary reference stars
induces a radially outward drift in the reference frame.

A simple option for measuring accelerations of the secondary astrometric standard stars is to perform second-order kinematic fits on their positions, given that first-order fits have been used to measure their proper motion values.  However, it is not physically realistic to fit second-order polynomials in the \textit{X} and \textit{Y} directions independently, as we know \textit{a priori} that the second-order motion is not random, but due to a gravitational potential of the supermassive black hole.   Thus, we take advantage of this by requiring that the acceleration term be radial towards Sgr A* in the fitting process.

The second-order, radially inward fits are performed in the direction of the black hole. 
A rotation matrix is used to rotate the x and y coordinates into a radial and tangential system. The angle of rotation for each star is determined by its average position, weighted by the square of its positional uncertainties.
After rotating the position of each star, a simple first-order fit is done in the tangential direction, assuming that the only acceleration will be radially inward. A second-order kinematic fit is performed in the radial direction, constrained by the range of physically allowed accelerations for each star, which is a function of the line-of-sight distance of the star with respect to the SMBH.  
The minimum possible acceleration is zero for every star, in the limit where the line-of-sight distance is infinity. 
%XXX Typo? clarify what you mean by position being infinity XXX  
On the other hand, the maximum possible acceleration occurs when the star's line-of-sight distance is the same as that of Sgr A*. This is easily estimated by taking the astrometric distance to SgrA* as the physical distance: $a_{r,max}=-GM/r_{2d}^2$. The polynomial fit in each direction is combined and rotated back to the Sgr A*-rest reference frame, giving second-order polynomial coefficients in both x and y directions. 

Simulations of the reference frame construction process show that using the first-order kinematics for the secondary astrometric stars leads to an artificial outward radial acceleration on average of 4.40 $\pm$ 0.03 $\mu$as yr$^{-2}$ (see Section~\ref{section:discussion_acceleration}).  When this effect is applied to S0-2's orbit, this systematic outward radial acceleration was shown to overestimate the inferred amount of extended mass by 6000 $M_{\odot}$.

\subsection{Systematic Uncertainties in the Kinematic Model}

For our final model uncertainty, we calculate a jackknife resampling uncertainty for the parameters in the kinematic models (position, velocity, and acceleration).   In this jackknife, one maser at a time is dropped from the reference frame construction.  The jackknife analysis measures systematic errors not captured by the statistical modeling.  
The jackknife bias and variance are expressed as \citep{Gottlieb2001}:
$x_{bias} = (n-1) (\bar{x}_{n-1} - x_n)$ and
$\sigma^2 (x_n) \leq \frac{n-1}{n} \Sigma^{n}_{i=1} (x_{n-1,i} - \bar{x}_{n-1})^2$,
where $n$ is the sample size of the masers (seven here), $x_n$ is the corresponding value derived using the full sample, $x_{n-1,i}$ is the value derived by using a subset that excludes the $i$th maser, and $\bar{x}_{n-1}$ is the average of these subsets.

\section{Results} 
\label{section:catalog}

Table~\ref{table:absolute_refs} presents our new catalog of 150 infrared astrometric standard stars and their kinematic models. These stars are a subset of 1106 stars for which the proper motions were measured on the maser mosaic field of view, selected for the use of transforming the narrow-band central-10" data \citep{Jia:2019}.
For each star, its positions and first- and second-order proper motion models are listed, as well as whether the star is used in the narrow-band cross-epoch alignment (see Section~\ref{section:discussion} for details).  
In addition, for each star, both statistical and systematic uncertainties are listed, as well as the bias values estimated from the jackknife method.    It should be noted that the systematic uncertainties are highly correlated between stars, which is explored below in Section~\ref{sec:systematic_comparison}.  

\begin{figure}[!ht]
    \epsscale{1.4}
    \hspace*{-1.cm} 
    \plotone{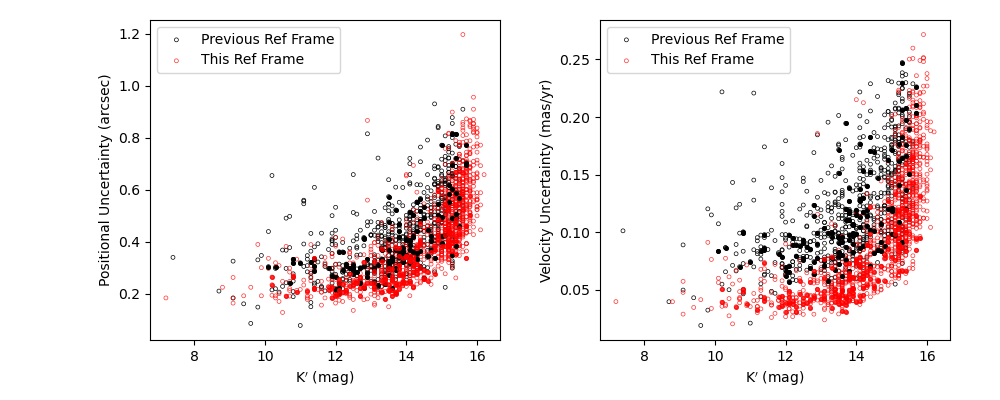}
    \caption{Positional ({\it left}) and proper motion ({\it right}) uncertainties of astrometric reference stars.  Those in the previous reference frame are shown in black, while those from the current reference frame in red.  The stars used in the narrow-band cross-epoch alignment to transform the observed positions to the reference coordinate system are shown by solid colors.}
    \label{fig:pos_vel_err}
\end{figure}

In order to show how much the current reference frame has improved since the last version \citep{Sakai_2019}, the positional and proper motion uncertainties are plotted as a function of $K^{\prime}$ magnitude in Figure~\ref{fig:pos_vel_err}.  It is clear in both panels that the current reference frame is significantly better.  Focusing on the stars brighter than $K^{\prime} = $14.0, the positional uncertainties improved on average from 0.35 mas to 0.27 mas, and those in the proper motion improved from 0.09 mas/yr to 0.05 mas/yr.

%Figure 3
% on laptop: ~/Research/MyPapers/referenceframepaper/pos_vel_acc_err.py

In Appendix~\ref{section:jackknife_results_ref_stars}, the results of the full jackknife analysis are reported.  We list the same subset of 150 stars in Table~\ref{table:absolute_refs} that are used in the measurements of stellar orbits in the central 10-arcsecond region of the GC discussed in Section \ref{section:discussion}.

%##  FIGURE 2  "weighted average" ########################
\begin{figure*}
    \hspace*{0cm}\includegraphics[clip, trim=0.0cm 3.0cm 0.0cm 0.0cm, width=0.9\textwidth]{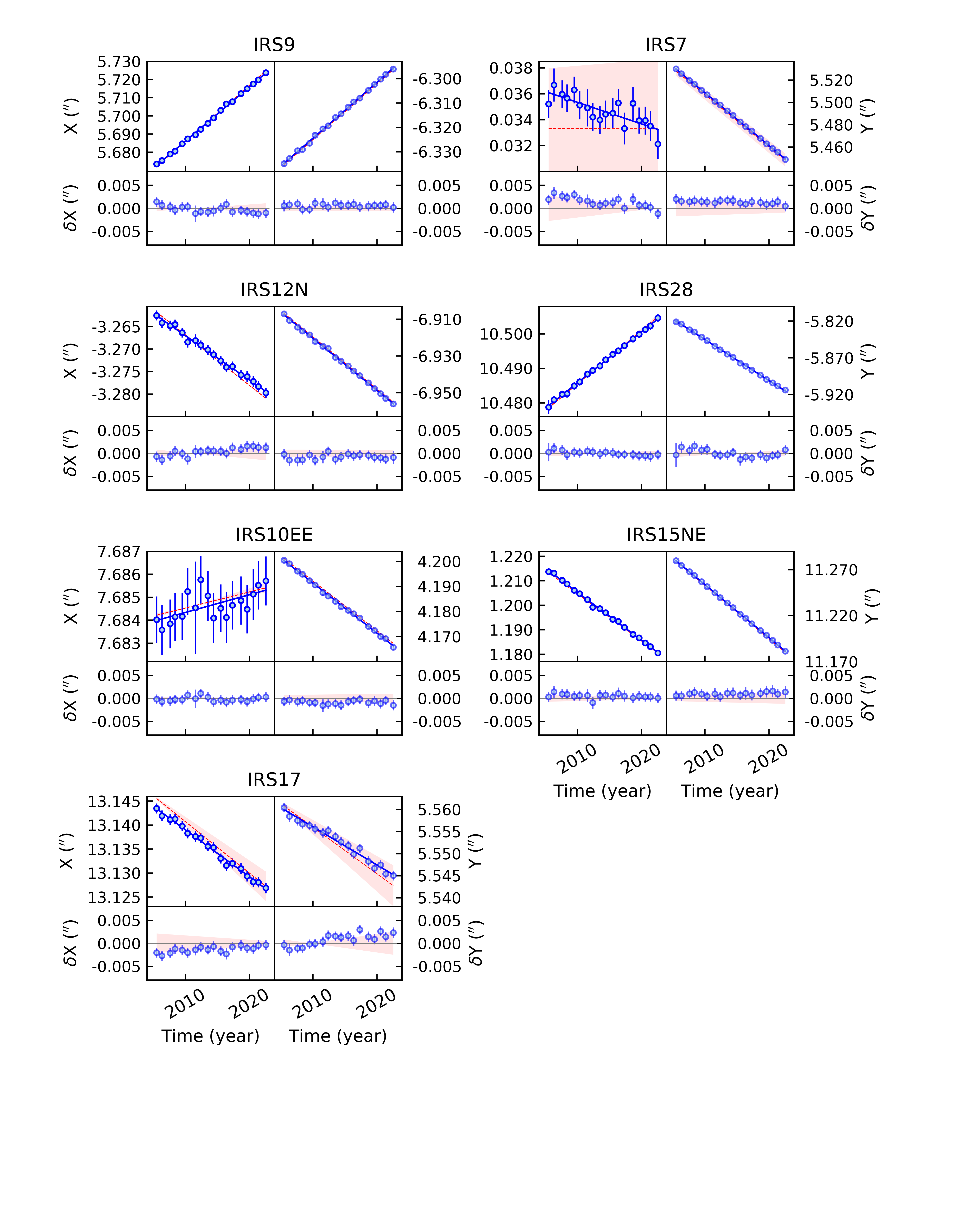}
    \caption{The positions over time for the seven masers, one per panel, in both the $X$/east (top left) and $Y$/north (top right) directions.  The fits to the IR and radio proper motions are over-plotted by blue and red lines respectively.  
    The 1$\sigma$ error limits in the radio proper motions are shown by the red shaded regions.
    In the bottom panels, the residuals of the IR observed points with respect to the radio positions are plotted for each maser.  The red error envelopes show the uncertainty in the radio velocities.
    %XXX Anything going on w IRS17, where all the blue data points are suspiciously off to one side of the red error envelopes?
    }
    \label{fig:masers}
\end{figure*}
%on urania: /local/AbsoluteRef2017/2024_10_31/scripts/xyposALL.png
% code on urania: /local/code/refframe/xyposALL.py

% on rhea
% /Users/shokosakai/Research/MyPapers/referenceframepaper/tables2_3/table3.py
%\begin{longrotatetable}
\begin{deluxetable*}{rrrrrrrrrrrrrrrr}
\rotate
\tabletypesize{\tiny}
\tablewidth{0pt}
\tablecaption{Secondary IR Astrometric Standard Stars} 
\label{table:absolute_refs}
\tablehead{
    \colhead{Name} & 
    \colhead{$K^{\prime}$} & 
    \colhead{$T_{0,IR}$} &
    \colhead{Radius} &
    \multicolumn{2}{c}{$\Delta$R.A.} &
    \multicolumn{2}{c}{$\Delta$Dec } &
    \multicolumn{2}{c}{$v_{R.A.}$} &
    \multicolumn{2}{c}{$v_{Dec}$} &
    \multicolumn{2}{c}{$a_{R.A.}$} &
    \multicolumn{2}{c}{$a_{Dec}$} \\
    \colhead{} &
    \colhead{} &
    \colhead{} &
    \colhead{} &
    \colhead{$\Delta$R.A. (stat,sys)} &
    \colhead{bias} &
    \colhead{$\Delta$Dec (stat,sys)} &
    \colhead{bias} &
    \colhead{$v_{R.A.} (stat,sys)$} &
    \colhead{bias} &
    \colhead{$v_{Dec}$ (stat,sys)} &
    \colhead{bias} &
    \colhead{$a_{R.A.}$ (stat,sys)} &
    \colhead{bias} &
    \colhead{$a_{Dec}$ (stat,sys)} &
    \colhead{bias} \\
    \colhead{(mag)} &
    \colhead{(year)} &
    \colhead{(arcsec)} &
    \colhead{(mas)} &
    \colhead{(mas)} &
    \colhead{(mas)} &
    \colhead{(mas)} &
    \colhead{(mas/yr)} &
    \colhead{(mas/yr)} &
    \colhead{(mas/yr)} &
    \colhead{(mas/yr)} &
    \colhead{(mas/yr$^{2}$)} &
    \colhead{(mas/yr$^{2}$)} &
    \colhead{(mas/yr$^{2}$)} &
    \colhead{(mas/yr$^{2}$)}  \\ 
}
\startdata
S0-9       &  14.4 &  2014.5 &   0.68 &    265.58 ( 0.32, 0.17) &  -0.10 &   -628.24 ( 0.38, 0.77) &   0.48 &      8.62 ( 0.06, 0.08) &   0.02 &     -5.85 ( 0.05, 0.02) &  -0.02 &     -7.36 ( 0.01, 3.12) &   7.36 &     16.51 ( 0.02, 6.19) & -16.50 \\ 
S0-13      &  13.4 &  2013.9 &   0.69 &    562.43 ( 0.22, 0.10) &   0.14 &   -398.81 ( 0.21, 0.76) &   0.22 &      1.65 ( 0.03, 0.08) &  -0.01 &      2.92 ( 0.04, 0.02) &  -0.01 &     -0.00 ( 0.01, 0.00) &   0.00 &      0.00 ( 0.01, 0.00) &   0.00 \\ 
S0-12      &  14.4 &  2014.7 &   0.70 &   -547.27 ( 0.24, 0.11) &   0.18 &    430.40 ( 0.22, 0.76) &   0.11 &      1.06 ( 0.04, 0.07) &  -0.01 &      3.06 ( 0.04, 0.03) &  -0.01 &      3.21 ( 0.01, 5.14) &  -3.14 &     -2.91 ( 0.01, 3.84) &   2.86 \\ 
S0-14      &  13.8 &  2014.1 &   0.80 &   -746.85 ( 0.24, 0.08) &   0.13 &   -293.26 ( 0.28, 0.79) &   0.17 &      2.34 ( 0.03, 0.08) &  -0.00 &     -1.67 ( 0.05, 0.03) &  -0.01 &      0.00 ( 0.01, 0.00) &   0.00 &      0.00 ( 0.01, 0.00) &   0.00 \\ 
S1-5       &  12.6 &  2013.9 &   0.92 &    303.61 ( 0.16, 0.11) &   0.10 &   -871.50 ( 0.31, 0.70) &   0.10 &     -3.81 ( 0.03, 0.08) &  -0.00 &      4.05 ( 0.04, 0.02) &  -0.00 &     -0.00 ( 0.01, 0.00) &   0.00 &      0.00 ( 0.02, 0.00) &   0.00 \\ 
S1-1       &  13.1 &  2014.1 &   1.07 &   1064.96 ( 0.26, 0.16) &   0.15 &     38.12 ( 0.21, 0.68) &   0.16 &      5.78 ( 0.03, 0.07) &  -0.00 &      1.01 ( 0.04, 0.03) &  -0.00 &      3.43 ( 0.01, 4.78) &  -3.43 &     -0.00 ( 0.00, 0.00) &   0.00 \\ 
S1-10      &  14.9 &  2015.0 &   1.08 &  -1077.03 ( 0.39, 0.14) &   0.17 &     -6.87 ( 0.36, 0.78) &   0.18 &      4.41 ( 0.06, 0.07) &  -0.00 &      1.34 ( 0.07, 0.04) &  -0.01 &      0.00 ( 0.02, 0.00) &   0.00 &      0.00 ( 0.00, 0.00) &   0.00 \\ 
irs16NW    &  10.2 &  2014.1 &   1.23 &    104.78 ( 0.18, 0.08) &   0.06 &   1222.23 ( 0.19, 0.70) &   0.12 &      6.01 ( 0.03, 0.07) &   0.00 &      0.53 ( 0.02, 0.03) &  -0.00 &      0.57 ( 0.00, 1.09) &  -0.57 &     -0.98 ( 0.01, 8.24) &   0.93 \\ 
S1-34      &  13.1 &  2012.7 &   1.33 &    882.13 ( 0.29, 0.14) &   0.15 &   -996.97 ( 0.32, 0.63) &   0.07 &      2.76 ( 0.05, 0.08) &   0.00 &     -1.06 ( 0.05, 0.03) &  -0.00 &     -0.00 ( 0.02, 0.00) &   0.00 &      0.00 ( 0.02, 0.00) &   0.00 \\ 
\enddata
\tablecomments{Many of the acceleration measurements are $0.000$.  Acceleration values are estimated using constrained fits, as described in Section~\ref{section:kinematic_modeling}.  }
\tablecomments{Table~\ref{table:absolute_refs} is published in its entirety in the machine-readable format. A portion is shown here for guidance regarding its form and content.}
\end{deluxetable*}

\subsection{Agreement between Radio and IR maser data}

A metric used to assess the accuracy of the AO reference frame -- how close it is to the Sgr A*-rest system -- is to compare the IR and radio positions and proper motions of seven masers, which should indicate how close the IR reference frame is to the radio coordinate system.  
In Table~\ref{tab:maser_polyfit}, weighted averages of the differences in the positions and proper motions of seven masers are listed, as well as the weighted mean value.  In addition, the IR positions as a function of time for each maser are plotted in Figure~\ref{fig:masers}.  The IR positions transformed to the radio data from \cite{Darling2023} agree within $-0.009 \pm 0.438$ mas and $0.031 \pm 0.457$ mas in the $X$ and $Y$ direction, respectively.  
If the IR reference frame were perfectly aligned with that of the radio, then the average of the difference between the IR and radio positional and kinematic values should be zero. The uncertainties associated with the difference (between the radio and IR positions) indicate the scatter in that zero point.
The velocities match with the \cite{Darling2023} values within $-0.016 \pm 0.013$ mas/yr and $0.003 \pm 0.016$ mas/yr in the $X$ and $Y$ direction, respectively.  In the previous reference frame, the positional and velocity differences between the IR and radio data were $0.015 \pm 0.458$ mas in $X$, $0.033 \pm 0.455$ mas in $Y$, $0.005 \pm 0.018$ mas/yr in $V_x$ and $0.004 \pm 0.025$ mas/yr in $V_y$ \citep{Sakai_2019}.  The uncertainties in the $X$ and $Y$ positions here, unfortunately, are dominated by the uncertainties in the optical distortion corrections (1 mas) applied in the reduction stage of NIRC2 images, and do not show any substantial improvement. The velocity differences have become more precise compared to the previous version of the reference frame.  In particular, we have now achieved the accuracy of 0.2 mas yr$^{-1}$ required for the measurement of precession \citep{Weinberg2005}.

%%%%  TABLE 2 %%%%%

% Data in /local/code/refframe/Papers/maser_polyfit_polar_2024_10_31.tex
% code to create this table: /local/code/refframe/Papers/distDAR.py
\begin{deluxetable*}{lrccccccc}
\rotate
\tabletypesize{\tiny}
\tablewidth{0pt}
\tablecaption{Comparison of SiO Masers Astrometry (IR vs Radio)}
\tablehead{
  \colhead{Maser} & 
  \colhead{$K$} & 
  \colhead{$\tilde{\chi}^{2}$\tablenotemark{a}} & 
  \colhead{IR $T_0$} & 
  \colhead{IR + Radio $T_0$\tablenotemark{b}} & 
  \colhead{[IR - Radio] X Position\tablenotemark{c}} & 
  \colhead{[IR - Radio] Y Position\tablenotemark{c}} & 
  \colhead{[IR - Radio] X Velocity} & 
  \colhead{[IR - Radio] Y Velocity} \\ 
  \colhead{} & 
  \colhead{(mag)} & 
  \colhead{} & 
  \colhead{(year)} & 
  \colhead{(year)} & 
  \colhead{(mas)} & 
  \colhead{(mas)} & 
  \colhead{(mas yr$^{-1}$)} & 
  \colhead{(mas yr$^{-1}$)} 
}
\startdata
           IRS 9  &  9.063  & 0.20  & 2014.1  & 2016.4  & -0.222 $\pm$  1.009 $\pm$  0.111  &  0.578 $\pm$  1.005 $\pm$  0.266  & -0.099 $\pm$ 0.022 $\pm$ 0.016  &  0.002 $\pm$ 0.019 $\pm$ 0.033 \\
           IRS 7  &  7.658  & 0.23  & 2013.9  & 2013.6  &  1.390 $\pm$  1.014 $\pm$  5.000  &  1.367 $\pm$  1.002 $\pm$  5.000  & -0.164 $\pm$ 0.037 $\pm$ 0.044  & -0.047 $\pm$ 0.015 $\pm$ 0.093 \\
         IRS 12N  &  9.538  & 0.22  & 2014.0  & 2016.6  &  0.353 $\pm$  1.007 $\pm$  0.178  & -0.755 $\pm$  1.011 $\pm$  0.205  &  0.136 $\pm$ 0.022 $\pm$ 0.021  &  0.004 $\pm$ 0.027 $\pm$ 0.024 \\
          IRS 28  &  9.328  & 0.23  & 2014.4  & 2014.3  &  0.051 $\pm$  1.003 $\pm$  0.301  &  0.065 $\pm$  1.015 $\pm$  0.501  & -0.072 $\pm$ 0.019 $\pm$ 0.050  & -0.087 $\pm$ 0.044 $\pm$ 0.088 \\
        IRS 10EE  & 11.270  & 0.20  & 2013.9  & 2015.6  & -0.165 $\pm$  1.009 $\pm$  0.125  & -0.844 $\pm$  1.005 $\pm$  0.183  &  0.007 $\pm$ 0.019 $\pm$ 0.017  & -0.012 $\pm$ 0.019 $\pm$ 0.020 \\
        IRS 15NE  & 10.198  & 0.11  & 2013.9  & 2011.2  &  0.483 $\pm$  1.005 $\pm$  0.202  &  0.924 $\pm$  1.003 $\pm$  0.298  & -0.032 $\pm$ 0.016 $\pm$ 0.019  &  0.033 $\pm$ 0.013 $\pm$ 0.028 \\
          IRS 17  &  8.910  & 0.36  & 2014.0  & 2009.5  & -1.344 $\pm$  1.007 $\pm$  1.163  &  0.810 $\pm$  1.018 $\pm$  1.828  &  0.093 $\pm$ 0.019 $\pm$ 0.165  &  0.194 $\pm$ 0.035 $\pm$ 0.240 \\
\\
\tableline
Weighted Average\tablenotemark{d}  &         & 0.22  &         & 2013.9  & -0.009 $\pm$  0.438  &  0.031 $\pm$  0.457  & -0.016 $\pm$ 0.013  &  0.003 $\pm$ 0.016 \\
Weighted Average from \cite{Sakai_2019} &         & 0.17  &         & 2008.5  & 0.015 $\pm$  0.458  &  0.033 $\pm$  0.455  & 0.005 $\pm$ 0.018  &  0.004 $\pm$ 0.025 \\
\enddata
\tablecomments{Infrared (first) and radio (second) formal uncertainties are reported for each maser's position and velocity. Average distortion errors ($\sigma\sim$1 mas) for each maser are added in quadrature to the infrared formal uncertainties. $X$ and $Y$ increase to the east and north, respectively.}
\tablenotetext{a}{$\tilde{\chi}^2$ is the average of the $X$ and $Y$ $\chi^2$ per degree of freedom.}
\tablenotetext{b}{Average $T_0$ from both IR and radio measurements weighted by velocity errors (see \cite{Sakai_2019})}
\tablenotetext{c}{Positional offsets computed for the common epoch of 2013.9.}
\tablenotetext{d}{Weighted average and error in the weighted average are reported for all columns except the $\tilde{\chi}^2$ and $T_0$ columns, where we report the average.}
\label{tab:maser_polyfit}
\end{deluxetable*}
%%%%%

\subsection{Systematic Errors in the Reference Frame}
\label{sec:systematic_comparison}

In order to characterize the reference frame, two metrics are used here to assess the systematic uncertainties:  the first focuses on the variation in the distribution of jackknife biases and variances in the central arcsecond, in the immediate region surrounding Sgr A*, where the orbits of the stars closest to the GC are measured.  The second method examines those over the entire 22" by 22" NIRC2 mosaic field. 

For the first method, we focus on the ten closest stars found within the central arcsecond of Sgr A* that are common in both reference frames (\cite{Sakai_2019} and the new one presented in this paper).  The positions and velocities of these stars are measured for all seven jackknife cases, and used to calculate the bias and variance. Most stars in this region accelerate due to the central SMBH, and move in and out of the central arcsecond region.  Thus, ten stars that are common in both reference frames (S0-4, S0-6, S0-7, S0-9, S0-12, S0-13, S0-14, S0-32, S1-1, and S1-5) are selected to calculate the biases and variances. The results are shown in Table~\ref{tab:dom_in_refframe}, in which the average values for biases and variances of ten stars are listed.  

It is quite clear that the values of bias and variance for both the positions and velocities of the current reference frame have decreased significantly, by a factor of two to more than ten, compared to those of the previous reference frame.  This suggests that the systematic uncertainties in the SMBH parameters estimated using the short-period stars, such as S0-2, should decrease as well, if the systematics are stemming mostly from the reference frame.  

\begin{figure*}
    \hspace{-2.5cm}
    \includegraphics[width=23cm]{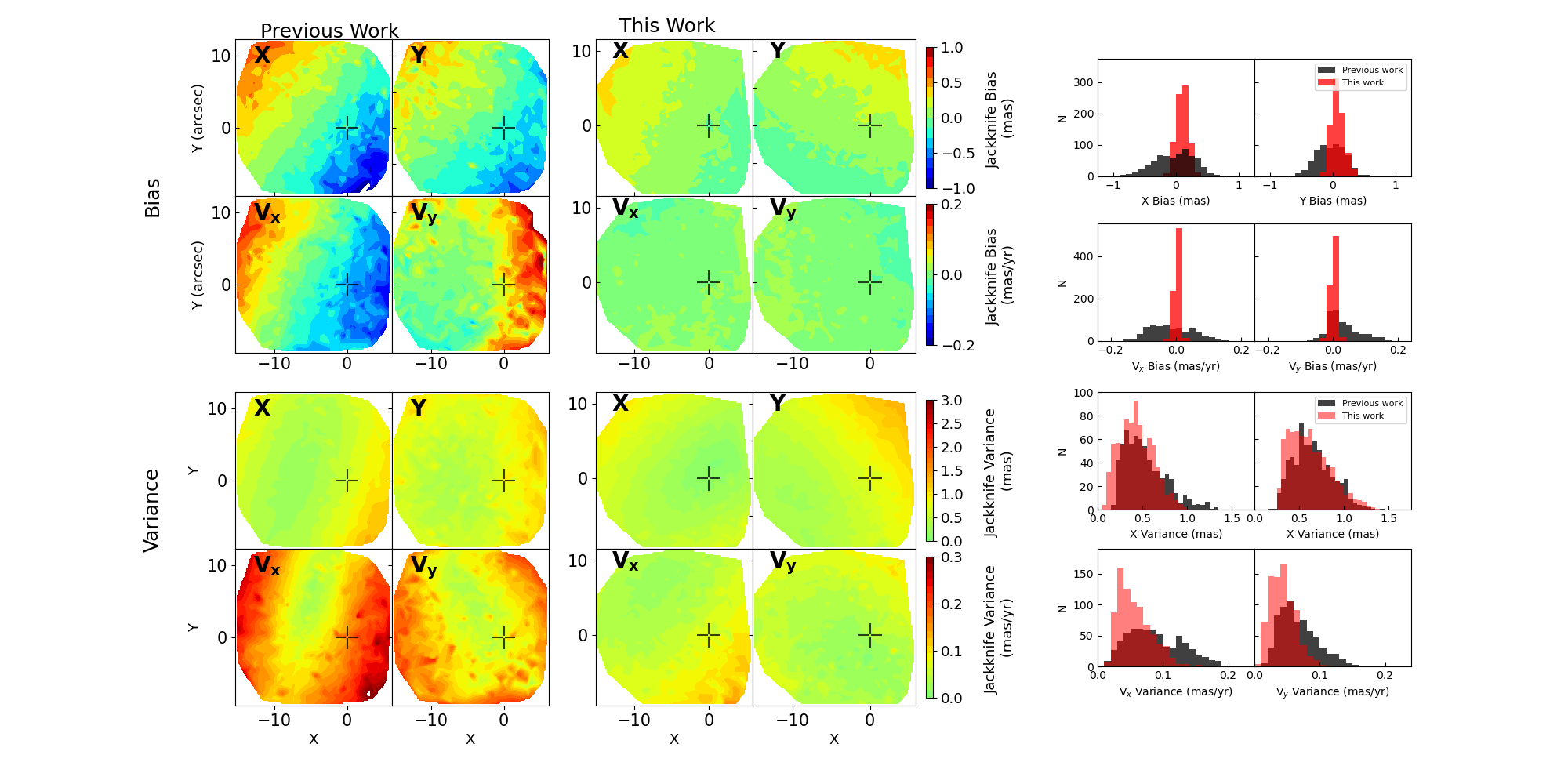}
    \caption{A set of panels on top show the positional and velocity biases from the drop-one-maser jackknife analysis, calculated at $t_0 = 2013.9$, which is the $t_0$ of seven masers from both IR and radio measurements weighted by velocity errors (see Table~3). The four panels on the left and in the middle correspond to the 2017 \citep{Sakai_2019} and 2022 reference frame presented here respectively. The position of Sgr A* is indicated by a black cross.  The histograms on the right show the comparison between the two reference frames.  Note that in the 2017 reference frame, the first-order models were used for estimating the kinematics of the astrometric reference stars.  
    The bottom set of panels show the variances from the drop-one-maser jackknife analysis.}  
    \label{fig:jackknife_bias_nirc2}
\end{figure*}

\begin{figure}   
\hspace{-1cm}
\includegraphics[width=0.54\textwidth]{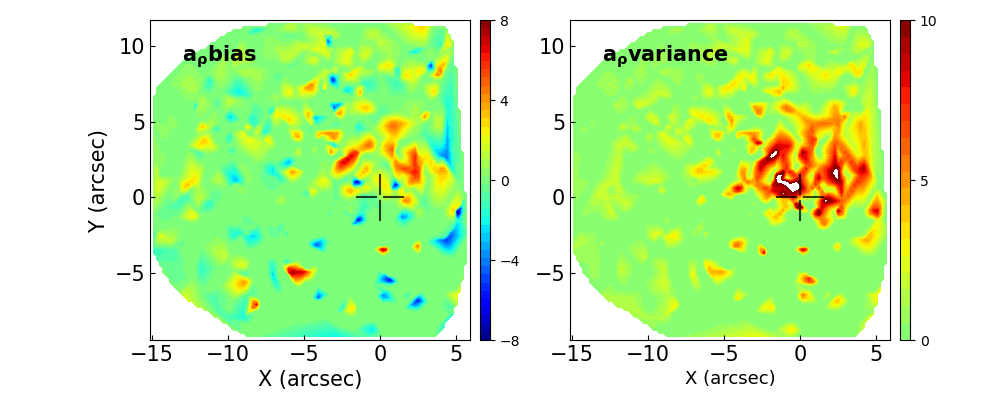}
\caption{Radial acceleration biases (\textit{left}) and variances (\textit{right}) from the drop-one-maser jackknife analysis are shown. The position of Sgr A* is indicated by a black cross. The units of the bias and variance values are represented by the colorbars.} 
\label{fig:jackknife_arho}
\end{figure}

The results of the second test also show the improvement in ``flattening" the reference frame, ie. with reduced spatial variation across the field. 
Figure~\ref{fig:jackknife_bias_nirc2} shows the bias ({\it top}) and variance ({\it bottom}) in positions and velocities from the jackknife analysis, and Figure~\ref{fig:jackknife_arho} shows those in acceleration. Because the previous reference frame from Sakai et al. (2019) was based on first-order kinematics of astrometric standard stars, we cannot compare systematic uncertainties in acceleration measurements. 
The set of four panels on the left in Figure~\ref{fig:jackknife_bias_nirc2} correspond to the previous reference frame, while the middle set shows the current reference frame.  The histograms on the right show the comparison of the distributions of the bias and variance in both reference frames. 
Again, Figure~\ref{fig:jackknife_bias_nirc2} clearly shows that the current updated reference frame is much flatter, especially in the velocities, suggesting that the systematic uncertainties from selecting seven masers have reduced significantly.
Figure 6 shows that the acceleration biases and variances are more or less radially dependent. We expect this trend as the magnitude of radial acceleration increases towards Sgr A*. However, both bias and variance tend to be larger in the quadrant ($x > 0$ and $y > 0$). This is the focus of the ongoing effort to improve the reference frame further.

% calculations in /local/code/refframe/DOM/
% calc_dom_sigma.py  and jackknife_points_central_vel.py
\begin{deluxetable*}{lcccccc}[!ht]
    \label{tab:dom_in_refframe}
    \tabletypesize{\small}
    \tablecaption{Jackknife Results of the Ten Nearest Stars to Sgr A*}
    \tablecolumns{10}
    \tablehead{
    \colhead{Reference Frame}&
    \colhead{Keck Data}&
    \colhead{$t_0$} &
    \multicolumn4c{Bias $\pm$ Variance}
    \\
    \colhead{} &
    \colhead{} &
    \colhead{} &
    \colhead{X} &
    \colhead{Y} &
    \colhead{Vx} &
    \colhead{Vy} 
    \\
    \colhead{} &
    \colhead{(years)} &
    \colhead{(year)} &
    \colhead{(mas)} &
    \colhead{(mas)} &
    \colhead{(mas/yr)} &
    \colhead{(mas/yr)} 
}
\startdata
%    This Work & 2005-22& 2013.9 & 0.024 & 0.075 & 0.006 & -0.002 & 0.134 & 0.688 & 0.074 & 0.025 \\
%    Previous Work & 2005-17& 2008.5 & -0.245 & -0.180 & -0.084 & 0.024 & 0.573 & 0.694 & 0.107 & 0.040 \\
    This Work & 2005-22 & 2013.9 & 0.024 $\pm$ 0.134 & 0.075 $\pm$ 0.688 & 0.006 $\pm$ 0.074 & -0.006 $\pm$ 0.025 \\
    Previous Work & 2005-17 & 2008.5 & -0.245 $\pm$ 0.573 & -0.180 $\pm$ 0.694 & -0.180 $\pm$ 0.107 & -0.084 $\pm$ 0.040 \\
\enddata
\end{deluxetable*}

%%%% Figure 5
%/Users/shokosakai/Research/code/refframe/DOM on my laptop
%jackknife_contour_2023paper_bias_variance.py

%On laptop - contour_dom_bias_paper_10_31_arho_acc_plots.png  (~/code/refframe/DOM/)
%jackknife_contour_bias_2023paper_acc_plots.py

\section{Application of the AO Reference Frame to Narrow-field AO astrometry of Stars Around Sgr A*}
\label{section:discussion}

% "ALIGN" central 10
The primary objective of continuing to improve the reference frame is to increase the precision and accuracy of the orbit measurements of stars around the Galactic Center SMBH.  
The central 10" region of the Galactic center is observed annually using the NIRC2 imager on the Keck II Telescope \citep{Ghez:2008ty,Boehle:2016ko,Do2019}.  The central-10" observations have a smaller field of view than the wide-field mosaicked images used for the maser observations (which was presented in the previous section), but much deeper (hundreds of exposures, each 28 seconds long, instead of the total exposure time of ~400 seconds for the maser mosaic data).  The limiting magnitude of the central-10" images reaches $K_p$ $\sim$17.0-19.0 mag while that of the maser mosaic data is $\sim$16.0 mag.  

To measure the stellar kinematics, the central 10" images spanning 29 years from 1995 to 2023 need to be transformed to the reference coordinate system, with their stars cross-matched.  We follow the procedure described in detail by \cite{Jia:2019}.  In this Section, we report the data and methods used to align ~30 years of narrow-band data, and the impact of the new reference frame on the stellar-orbit analysis.  

\subsection{New Narrow-Field Data and Improved Methodology}

Since 1995, the stellar orbits in the Galactic Center region have been monitored using both Keck Telescopes at W.M. Keck Observatory. The earlier data from 1995 to 2004 were taken with speckle imaging, while those taken since 2005 have utilized the Adaptive Optics (AO). The speckle data used in the cross-epoch alignment of the central 10 data are the same as those presented in Table~1 in \cite{Jia:2019}. 
The AO observing setup is the same as that used for the maser mosaic data, as described in Section 2.1, except for the central 10 arcsec field, where a single position centered on Sgr A*, is observed. In addition, the central pointing exposure time is longer; each image is exposed for 2.8 seconds $\times$ 10 coadds, and the final combined image typically consists of a few tens to a couple of hundreds of individual images. 
A total of 82 epochs of imaging data were used in the cross-epoch alignment, 55 of which were taken with the AO setup. Since the publication of \cite{Jia:2019}, the AO data have been re-reduced using the Keck AO Imaging (KAI) data reduction package \citep{lu_2021_KAI}.
\cite{Jia:2019} presented the imaging data from 1995 to 2017.  Twenty-three additional epochs of data spanning from 2018 to 2023 are included in the cross-epoch alignment reported in this paper.  
A table summarizing all 55 epochs of AO data, for completeness, is found in the Appendix in \cite{Ghez_2026}.

The cross-epoch alignment of the narrow-field central-10 data is executed through a series of steps \citep{Jia:2019}.  The first is to transform the reference epoch (for which the May 2009 epoch is used) to the absolute reference frame defined by Table~\ref{table:absolute_refs}.
As discussed in the previous Section, the kinematic models of the astrometric standard stars now include second-order acceleration terms. 
Thus in the cross-epoch alignment of the central-10" images, the expected stellar positions for each epoch are calculated by including the second-order terms.  

For the images taken with NIRC2 on the Keck 2 telescope, there is a residual optical distortion that is not accounted for, even after a distortion correction had been applied during the image reduction stage (see \cite{Yelda:2010ig}; \cite{Service2016}).  The residual distortion, which we call ``local distortion", is likely not static in time either.  The local distortions for stars used for orbit-fitting are calculated by examining the residuals in proper motion fits of stars closest to the SMBH and is described in Appendix~\ref{section:local_distortion}.

\subsection{Narrow-Band Cross-epoch Alignment Results}

\begin{figure}[h!]
    \hspace*{-0.4cm}\includegraphics[width=3.6in]{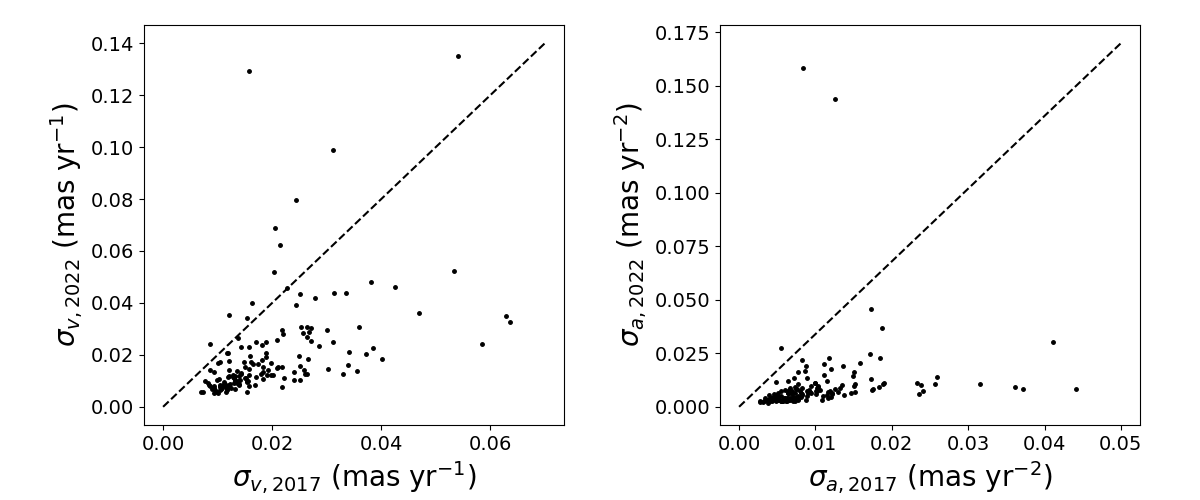}
    \caption{Comparisons of uncertainties in the velocity ({\it left}) and acceleration ({\it right}) measurements from the previous and current narrow-band cross-epoch alignment. The dashed line in each panel corresponds to case in which the two uncertainties are equal.}
    \label{fig:vel_acc_comparison}
\end{figure}

In the narrow-field alignment of the central-10" images, proper motions of 2008 stars were measured using 81 epochs (26 using speckle observations and 55 with AO).  In order to determine whether the cross-epoch alignment presented here has improved since \cite{Jia:2019}, the comparisons of uncertainties in the velocity and acceleration measurements from the two cross-epoch alignments for 150 stars used as astrometric standard stars are shown in Figure~\ref{fig:vel_acc_comparison}.  For the majority of the stars, the uncertainties in both the velocities and accelerations are better by a factor of two or more, indicating that the updated cross-epoch alignment with the updated reference frame and longer time baseline lead to better kinematic estimates.

\begin{figure}[h!]
    \hspace*{-0.8cm}\includegraphics[width=4.2in]{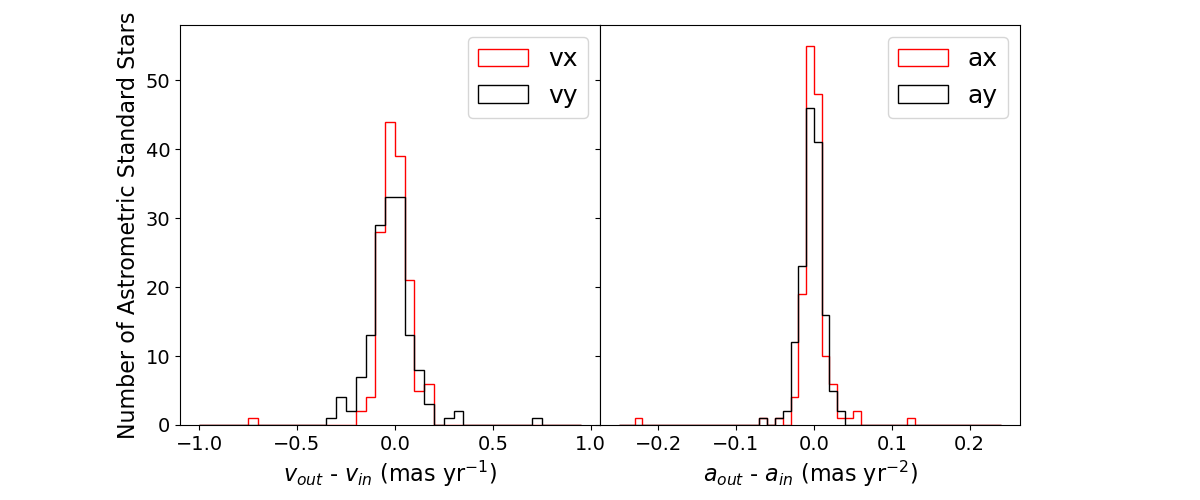}
    \caption{Difference between the input and output velocity ({\it left}) and acceleration measurements in the cross-alignment of narrow-band astrometric data.}
    \label{fig:align_in_out_comparison}
\end{figure}

We also examine the differences in input and output velocities and accelerations of the astrometric standard stars in the cross-epoch alignment of central 10" images.  The input velocities and accelerations are those in the reference frame, estimated using the methods from Section~\ref{section:methods}.  They are used to transform positions measured on the IR images to the common coordinate system.  The output proper motions are those calculated using the transformed positions after cross-aligning all 81 epochs of narrow-band data.  We expect these differences to be close to zero if the reference frame were created correctly and if the narrow-band astrometric points were transformed to the Sgr A*-rest coordinate system accurately.  In Figure~\ref{fig:align_in_out_comparison}, histograms show the differences in the input and output velocities and accelerations.  The majority of the differences are small, within 1$\sigma$ uncertainties.

%on rhea.astro ~/Research/align/progs/refframe_paper_figures.ipynb

%on rhea.astro /Users/shoko/Research/align/prog/align_compare_before_after.py

\subsection{Inclusion of accelerations in the reference frame and in the cross-epoch alignment}
\label{section:discussion_acceleration}

% residual a_r figure
\begin{figure}
\centering
\includegraphics[width=3.6in]{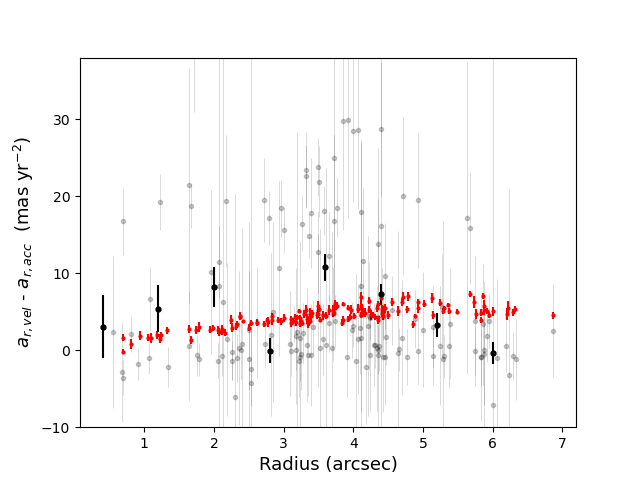}
\caption{The difference between the accelerations estimated using the velocity-only and acceleration-based cross-epoch alignments.
The grey circles represent the acceleration changes for 150 astrometric standard stars used in the cross-epoch alignment of the deep central-10 arcsec images. The black circles correspond to the mean difference for each 0.8 arcsec radius bin.  The red circles correspond to the simulation results using the same set of 150 astrometric standard stars.
}
\label{fig:r2d_ar}
\end{figure}
%on/local/Research/Papers/refframe2023/Paper_figures_tables.ipynb
%now on laptop /Users/shokosakai/Research/MyPapers/refframe2023/Paper_figures_tables.ipynb

Each observation of deep, central-10" images is transformed to on-sky coordinates using the kinematic models of astrometric standard stars.  In the past, the first-order velocities were used for the kinematic models. Now, as explained in Section~\ref{section:kinematic_modeling}, the second-order acceleration models are used instead.
This addition also improves the cross-epoch alignment of 
Here, we focus on what effect this improvement has had on the cross-epoch alignment of deep, central-10" images which is used to measure the orbits of stars nearest to the SMBH.

To assess the effect of allowing for a second-order reference frame,  
we compare accelerations measured from two cross-epoch alignments of positions 
using two reference frames: one including the second-order and another with only the first-order kinematics.
In Figure~\ref{fig:r2d_ar}, the differences between these two acceleration estimates are shown.  The light grey circles show the acceleration differences for 150 astrometric standard stars that are used to transform each epoch of positional data to the reference frame, while the black circles represent the mean difference for each
radial bin.  
The acceleration differences of most stars are around zero.  These stars are likely much further away from Sgr A* than their projected distances. This means that their inward radial acceleration is too small to measure. In this case, the difference in two acceleration measurements should be around zero.  For those stars that are close enough to the central SMBH, their radial acceleration values would be more negative in the accelerating reference frame, ie. positive residuals in Figure 9.

As mentioned briefly in Section~\ref{section:kinematic_modeling}, we have also run a simulation to see how much difference in the acceleration measurements this change in the reference frame might generate.
The ``ground truth" inputs -- the inward accelerations for the secondary astrometric standard stars -- were sampled from a Gaussian with a width of 27 $\mu$as/yr$^{-2}$.  This value was chosen because it was three times the additive error needed to make the tangential acceleration distribution Gaussian in \cite{Jia:2019}.  Then the cross-epoch alignment process was run twice using this set of simulated data, once using the accelerating reference frame, and another using a linear reference frame.
The red circles in Figure~\ref{fig:r2d_ar} represent the simulation results.  Although the observed data have large scatter, their overall trend follows the simulations.

\subsection{Sgr A*-IR Position in the Sgr A*$-$Radio rest frame}
\label{sec:sgra}
Our Galactic Center reference frame is defined as the SgrA*-rest coordinate system.  Thus, if it were perfectly estimated, then the position of Sgr A* recovered from the cross-epoch alignment of deep central-10" images should be zero in every epoch.  Thus, the deviation of its position from zero would provide another estimate of how close the reference frame is to the Sgr A*-rest coordinate system, as well as the systematic uncertainties in the output of orbit-fitting.

\begin{figure}
    \hspace*{-0.5cm}\includegraphics[width=3.5in]{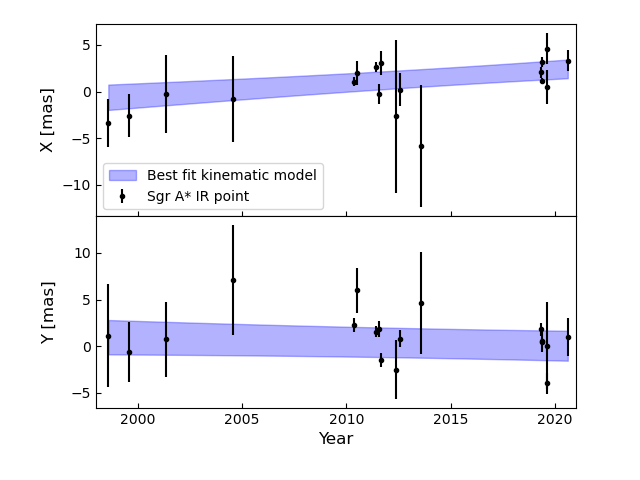}
    \caption{The positions of Sgr A* detected in 18 epochs of the deep central-10 images, superposed by blue envelopes which respresent the 1$\sigma$ uncertainties of the polynomial fits with additive errors based on Gaussian processes.}
    \label{fig:SgrA_IR}
\end{figure}

Out of 82 epochs of deep, central-10" images, SgrA* is detected in 18 of them.  
%Its X and Y positions are listed in Table~\ref{table:SgrApos}.  
Using the polynomial fits based on Gaussian processes as described in detail in Appendix B of \cite{Hosek2025_HST_GAIA}, the first-order proper motion values are measured.  We found that the use of an additive error kernel results in the optimal fits, by capturing the uncertainties in the scatter of the points.  The X and Y positions and velocities are given by: $X_t = (1.5352 \pm 0.3491) + (0.1381 \pm 0.0604) (t - 2014.165)$ mas yr$^{-1}$ and $Y_t = (0.3264 \pm 0.3354) + (-0.0414 \pm 0.0584) (t - 2014.165)$ mas yr$^{-1}$ respectively.  The corresponding fits are shown 
in Figure~\ref{fig:SgrA_IR} with blue envelopes as well in both panels.   The positions in the Y direction are all consistent with zero but in the X direction, unfortunately, they are a little more than 3$\sigma$ away from zero for epochs later than ~2020, suggesting a slight inconsistency with the Sgr A*-rest reference frame.  This could be due to the inability to estimate the position of Sgr A* accurately, as it is not a point source, and its centroid is not well measured.

% redoing figure : /Users/shokosakai/Research/MyPapers/Ref Frame 2026/plots/fig10_sgr_pts.ipynb
% on my laptop (2026)

\subsection{Impact of New Reference Frame on S0-2 Orbit}
\label{sec:jackknife}

The main objective of improving the Galactic center reference frame and investigating the various uncertainties associated with it is to understand the systematics in the orbits of short-period stars which are used to probe the gravitational potential around the SMBH.  The detailed analysis will be reported in our paper on precession of S0-2's orbit \citep{Ghez_2026}.  Here, we focus on the systematic dependence of the supermassive black hole parameters, specifically its position and velocity, on the selection of seven masers by applying a jackknife analysis.

\begin{figure*}
    \includegraphics[width=7in]{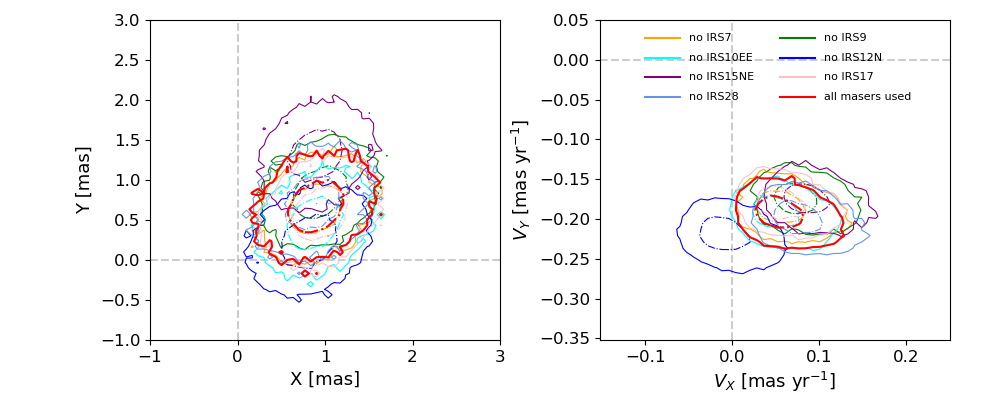}
    \caption{Systematic uncertainties in the positional and first-order proper motion measurements of the orbit of S0-2 in the cross-epoch alignment presented in Section~3.  The systematic errors are measured by dropping one maser at a time, and then re-estimating the reference frame and the cross-epoch alignment each time.}
    \label{fig:nso_dom}
\end{figure*}

In Section~\ref{sec:systematic_comparison}, the results of the jackknife analysis applied to the maser mosaic data were presented, in which each of the seven masers was dropped at a time and a reference frame was determined using only the six remaining masers.  The cross-epoch alignment of the central-10" images was also run seven times, each time using one of the ``drop one" reference frames.
Finally, the orbit was fit to the positional data from each cross-epoch alignment run as well as radial velocity data of the star S0-2, presented in \cite{Ghez_2026}. In Figure~\ref{fig:nso_dom}, the position ($X$ and $Y$) and proper motion ($Vx$ and $Vy$) of the central potential from seven `drop one maser' runs are shown.   

Although the systematic uncertainties have decreased significantly (see Table~\ref{tab:dom_in_refframe}), there is still room for improvement in the reference frame.  As one can see in Figure~\ref{fig:nso_dom}, excluding IRS12N still makes a substantial difference in the zero point in the orbit analysis, especially in the velocity plot. That is, this maser plays a relatively larger role in anchoring the coordinate system compared to other masers.  IRS12N is in the southwest corner of the maser mosaic field of view (see Figure~1), but fairly close to the central-10 area, compared to other masers.  It is also the furthest star from the tip-tilt star we use for the AO observations, which is in the northeast direction.  

One of the changes we have made in the more recent maser observations has been to obtain seven additional exposures centered on each maser (in addition to the 3x3 and 2x2 mosaics).  By placing the maser near the center of the NIRC2 field, the astrometric systematics due to wavefront errors and/or variable PSF are thus minimized.  
As indicated in Table~1,  we took the new maser-centered frames during three epochs (2012, 2021 and 2022).  If we estimate the reference frame without using the maser-centered data from these epochs, the average biases in positions and velocities calculated using the ten stars nearest to Sgr A* (the values corresponding to the results shown in Table~4) are larger by a factor of a few.  We expect these additional observations will provide a more stable reference frame in the future, as the time baseline of the maser-centered fields increases.

%/local/Papers/RefFrame2022/dom_plot_paper.py

\section{Summary}
\label{section:summary}

We present the updated Galactic center reference frame in which the orbits of stars nearest to Sgr A* are measured.  The reference frame here is defined such that Sgr A* is at zero and at rest.  
Several improvements were made in the construction of starlists from the larger mosaicked NIRC2 images, including the use of 
the updated radio kinematic data from \cite{Darling2023}, the use of lower-order polynomials when transforming pixels to on-sky coordinates in arcseconds, and the exclusion of the edges of NIRC2 images where the distortion correction uncertainties and the AO wavefront errors are large and not well estimated.  The updated reference frame presented in this work is accurate to 0.013 mas yr$^{-1}$ and 0.016 mas yr$^{-1}$ in the $X$ and $Y$ directions, respectively.

The precision of the reference frame has improved significantly since 2017 \citep{Sakai_2019}.  The systematic uncertainties, or biases estimated by the jackknife method, have particularly improved by an order of magnitude.  Variances in positions and velocities have also improved, especially in the $X$ direction. In addition, the systematic uncertainties have also become much ``flatter", with smaller dependence on the location within the maser mosaic field of view, as shown in Figure~\ref{fig:jackknife_bias_nirc2}.  Much of this is due to the use of the HST-Gaia dataset (Hosek et al 2025) as the reference starlist in the process of creating starlists for each epoch of maser observation.

\section{Acknowledgement}
\label{section:acknowledgement}

This work is supported by the National Science Foundation (award No. 1909554), the W.M.Keck Foundation (award No. 20170668), and the Gordon E \& Betty I. Moore Foundation (award No. 11458).  Additional support was received from the UCLA Galactic Center Star Society.  A.M.G. acknowledges support from her Lauren B. Leichtman and Arthur E. Levine Endowed Astronomy Chair. M.W.H. is supported by the Brinson Prize Fellowship.

We thank the staff of the Keck Observatory for their help in obtaining the observations. The
data presented herein were obtained at the W. M. Keck Observatory from telescope time allocated to the National Aeronautics and Space Administration through the agency’s scientific partnership with the California Institute of Technology and the University of California. The Observatory was made possible by the generous  financial support of the W. M. Keck Foundation. Finally, we wish to recognize and acknowledge the very significant cultural role and reverence that the summit of Maunakea has always had within the indigenous Hawaiian community. We are most fortunate to have the opportunity to conduct observations from this mountain.

\appendix

\section{Local Distortion Correction}
\label{section:local_distortion}
In this Appendix, we describe how the values of local distortion correction are calculated.  We use the method described in the Appendix of \cite{Jia:2019}.
First, the proper motions which can be modeled by linear, acceleration, or orbital models, are measured for each star within one arcsecond of the SMBH.  The residuals from the proper motion fits are then calculated, and the weighted mean of residuals is calculated for each epoch, which are then applied as local distortion corrections to three stars, S0-2, S0-8, and S0-38, which are currently used to investigate the gravitational potential of the SMBH \citep{Ghez_2026}.  A total of 22 stars are used to estimate the magnitudes of the local distortion. 
%xxx how many free parameters are in this residual optical distortion? XXX  
A linear, acceleration or orbit model was used for 2, 17 and 3 stars (S0-1, S0-5, and S0-16), respectively.  The uncertainties are calculated by a bootstrap method, as described in \cite{Jia:2019}.

\begin{figure}
    \epsscale{1.4}
    \hspace*{-1.cm}
    \plotone{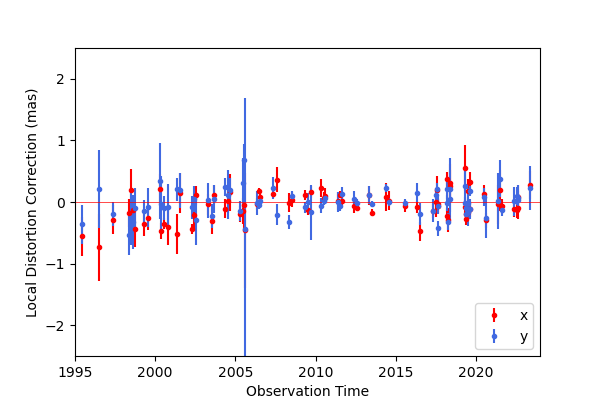}
    \caption{The local distortion corrections applied to orbit stars, calculated using 22 stars within the central arcsecond.}
    \label{fig:local_distortion}
\end{figure}

In Figure~\ref{fig:local_distortion}, the local distortion corrections applied to the stellar positions in each epoch of observation are plotted. 
If there were no higher-order optical distortion, then the residuals should be distributed randomly and consistent with zero within uncertainties.  However, as shown in Figure~\ref{fig:local_distortion}, there is a long-scale temporal pattern in both the $X$ and $Y$ directions, as well as some points that are not consistent with zero within a few sigmas. 
The uncertainties in the local distortion corrections are comparable to the astrometric and alignment errors. The final positional errors are calculated as the sum of all three errors in quadrature.

\section{Systematic Uncertainties in the Reference Frame: Jackknife Results}
\label{section:jackknife_results_ref_stars}
The systematic uncertainties in the reference frame are calculated by using a jackknife method. as described in Section~\ref{sec:systematic_comparison}, by dropping one maser at a time and re-constructing a set of astrometric standard stars.    
In Table~\ref{table:absolute_refs_dom} below, the positions, velocities and accelerations estimated for each jackknife case for the secondary astrometric standard stars used in the cross-epoch alignment of narrow-band central-10" images are tabulated.

% on urania
% /Users/shokosakai/Research/MyPapers/referenceframepaper/table2_dom.py
% files are table2_no*.tex
%\begin{longrotatetable}
\begin{deluxetable*}{llllcccccc}
%\rotate
\tabletypesize{\tiny}
\tablewidth{0pt}
\tablecaption{Secondary IR Astrometric Standard Stars} 
\label{table:absolute_refs_dom}
\tablehead{
    \colhead{Name} & 
    \colhead{$K^{\prime}$} & 
    \colhead{$T_{0,IR}$} &
    \colhead{Radius} &
    \colhead{$\Delta$R.A.} &
    \colhead{$\Delta$Dec} &
    \colhead{$v_{R.A.}$ } &
    \colhead{$v_{Dec}$ } &
    \colhead{$a_{R.A.}$} &
    \colhead{$a_{Dec}$ } \\
    \colhead{} &
    \colhead{(mag)} &
    \colhead{(yr)} &
    \colhead{(arcsec)} &
    \colhead{(arcsec)} &
    \colhead{(arcsec)} &
    \colhead{(mas/yr)} &
    \colhead{(mas/yr)} &
    \colhead{(mas/yr$^{2}$)} &
    \colhead{(mas/yr$^{2}$)} 
    \\ 
}
\startdata
\multicolumn{2}{l}{Drop IRS7} \\
S0-6       &   14.2 &   2014.2 &    0.35 &       -1.27 $\pm$   0.28 &     -346.46 $\pm$   0.37 & -5.178 $\pm$  0.053 &  2.808 $\pm$  0.048 &  0.000 $\pm$  0.000 &  0.000 $\pm$  0.021 \\
S0-7       &   15.2 &   2015.0 &    0.55 &      541.68 $\pm$   0.30 &      101.95 $\pm$   0.37 &  5.443 $\pm$  0.043 &  0.387 $\pm$  0.079 & -0.086 $\pm$  0.019 & -0.016 $\pm$  0.003 \\
S0-62      &   15.6 &   2015.6 &    0.58 &      136.61 $\pm$   0.42 &     -564.65 $\pm$   0.51 & -5.525 $\pm$  0.088 & -4.531 $\pm$  0.082 & -0.011 $\pm$  0.008 &  0.044 $\pm$  0.034 \\
S0-4       &   14.4 &   2013.4 &    0.60 &      475.00 $\pm$   0.34 &     -367.99 $\pm$   0.36 &  6.908 $\pm$  0.056 & -9.215 $\pm$  0.064 & -0.502 $\pm$  0.014 &  0.389 $\pm$  0.011 \\
S0-9       &   14.4 &   2014.5 &    0.68 &      265.44 $\pm$   0.32 &     -627.71 $\pm$   0.38 &  8.640 $\pm$  0.057 & -5.865 $\pm$  0.052 & -0.004 $\pm$  0.008 &  0.009 $\pm$  0.019 \\
S0-13      &   13.4 &   2013.9 &    0.69 &      562.58 $\pm$   0.22 &     -398.58 $\pm$   0.21 &  1.641 $\pm$  0.033 &  2.908 $\pm$  0.035 & -0.000 $\pm$  0.011 &  0.000 $\pm$  0.008 \\
S0-12      &   14.4 &   2014.7 &    0.70 &     -547.10 $\pm$   0.24 &      430.47 $\pm$   0.22 &  1.052 $\pm$  0.038 &  3.050 $\pm$  0.037 &  0.071 $\pm$  0.012 & -0.056 $\pm$  0.010 \\
S0-14      &   13.8 &   2014.1 &    0.80 &     -746.73 $\pm$   0.24 &     -293.05 $\pm$   0.28 &  2.333 $\pm$  0.035 & -1.678 $\pm$  0.053 &  0.000 $\pm$  0.012 &  0.000 $\pm$  0.005 \\
\multicolumn{2}{l}{\ldots} \\
\multicolumn{2}{l}{Drop IRS9} \\
S0-6       &   14.2 &   2014.2 &    0.35 &       -1.32 $\pm$   0.28 &     -346.30 $\pm$   0.38 & -5.207 $\pm$  0.053 &  2.824 $\pm$  0.051 &  0.000 $\pm$  0.000 &  0.000 $\pm$  0.022 \\
S0-7       &   15.2 &   2015.0 &    0.55 &      541.61 $\pm$   0.31 &      102.12 $\pm$   0.38 &  5.423 $\pm$  0.045 &  0.399 $\pm$  0.082 & -0.090 $\pm$  0.019 & -0.017 $\pm$  0.004 \\
S0-62      &   15.6 &   2015.6 &    0.58 &      136.49 $\pm$   0.43 &     -564.51 $\pm$   0.52 & -5.542 $\pm$  0.091 & -4.518 $\pm$  0.085 & -0.010 $\pm$  0.009 &  0.043 $\pm$  0.035 \\
S0-4       &   14.4 &   2013.4 &    0.60 &      475.08 $\pm$   0.34 &     -367.98 $\pm$   0.35 &  6.874 $\pm$  0.056 & -9.197 $\pm$  0.064 & -0.499 $\pm$  0.014 &  0.387 $\pm$  0.011 \\
S0-9       &   14.4 &   2014.4 &    0.68 &      265.25 $\pm$   0.34 &     -627.40 $\pm$   0.38 &  8.616 $\pm$  0.062 & -5.858 $\pm$  0.053 & -0.003 $\pm$  0.008 &  0.007 $\pm$  0.019 \\
S0-13      &   13.4 &   2013.9 &    0.69 &      562.56 $\pm$   0.23 &     -398.39 $\pm$   0.21 &  1.615 $\pm$  0.034 &  2.924 $\pm$  0.035 & -0.000 $\pm$  0.011 &  0.000 $\pm$  0.008 \\
S0-12      &   14.4 &   2014.7 &    0.70 &     -547.15 $\pm$   0.25 &      430.61 $\pm$   0.23 &  1.031 $\pm$  0.040 &  3.069 $\pm$  0.039 &  0.073 $\pm$  0.013 & -0.057 $\pm$  0.010 \\
S0-14      &   13.8 &   2014.0 &    0.80 &     -746.74 $\pm$   0.26 &     -292.87 $\pm$   0.29 &  2.310 $\pm$  0.037 & -1.661 $\pm$  0.055 &  0.000 $\pm$  0.013 &  0.000 $\pm$  0.005 \\
\multicolumn{2}{l}{\ldots} \\
\multicolumn{2}{l}{Drop IRS10EE} \\
S0-6       &   14.2 &   2014.2 &    0.35 &       -1.10 $\pm$   0.28 &     -346.77 $\pm$   0.37 & -5.172 $\pm$  0.054 &  2.808 $\pm$  0.049 &  0.000 $\pm$  0.000 &  0.000 $\pm$  0.021 \\
S0-7       &   15.2 &   2015.0 &    0.55 &      541.55 $\pm$   0.28 &      101.71 $\pm$   0.37 &  5.447 $\pm$  0.041 &  0.386 $\pm$  0.080 & -0.086 $\pm$  0.017 & -0.016 $\pm$  0.003 \\
S0-62      &   15.6 &   2015.6 &    0.58 &      136.69 $\pm$   0.40 &     -564.80 $\pm$   0.50 & -5.518 $\pm$  0.085 & -4.536 $\pm$  0.082 & -0.010 $\pm$  0.008 &  0.042 $\pm$  0.034 \\
S0-4       &   14.4 &   2013.4 &    0.60 &      475.01 $\pm$   0.35 &     -368.21 $\pm$   0.36 &  6.916 $\pm$  0.058 & -9.222 $\pm$  0.065 & -0.504 $\pm$  0.014 &  0.391 $\pm$  0.011 \\
S0-9       &   14.4 &   2014.4 &    0.68 &      265.20 $\pm$   0.32 &     -627.77 $\pm$   0.38 &  8.646 $\pm$  0.057 & -5.869 $\pm$  0.053 & -0.004 $\pm$  0.008 &  0.009 $\pm$  0.019 \\
S0-13      &   13.4 &   2013.9 &    0.69 &      562.56 $\pm$   0.22 &     -398.84 $\pm$   0.21 &  1.646 $\pm$  0.032 &  2.905 $\pm$  0.035 & -0.000 $\pm$  0.010 &  0.000 $\pm$  0.007 \\
S0-12      &   14.4 &   2014.7 &    0.70 &     -547.12 $\pm$   0.24 &      430.11 $\pm$   0.22 &  1.055 $\pm$  0.038 &  3.049 $\pm$  0.038 &  0.072 $\pm$  0.012 & -0.056 $\pm$  0.010 \\
S0-14      &   13.8 &   2014.0 &    0.80 &     -746.76 $\pm$   0.23 &     -293.23 $\pm$   0.28 &  2.336 $\pm$  0.033 & -1.678 $\pm$  0.053 &  0.000 $\pm$  0.011 &  0.000 $\pm$  0.004 \\
\multicolumn{2}{l}{\ldots} \\
\multicolumn{2}{l}{Drop IRS12N} \\
S0-6       &   14.2 &   2014.4 &    0.35 &       -2.05 $\pm$   0.27 &     -346.44 $\pm$   0.40 & -5.103 $\pm$  0.051 &  2.783 $\pm$  0.051 &  0.000 $\pm$  0.000 &  0.000 $\pm$  0.022 \\
S0-7       &   15.2 &   2015.1 &    0.55 &      542.31 $\pm$   0.32 &      101.55 $\pm$   0.38 &  5.504 $\pm$  0.046 &  0.361 $\pm$  0.082 & -0.092 $\pm$  0.020 & -0.017 $\pm$  0.004 \\
S0-62      &   15.6 &   2015.7 &    0.58 &      136.48 $\pm$   0.39 &     -565.27 $\pm$   0.50 & -5.474 $\pm$  0.083 & -4.545 $\pm$  0.080 & -0.008 $\pm$  0.008 &  0.034 $\pm$  0.034 \\
S0-4       &   14.4 &   2013.6 &    0.60 &      476.05 $\pm$   0.35 &     -369.79 $\pm$   0.37 &  6.911 $\pm$  0.057 & -9.173 $\pm$  0.065 & -0.502 $\pm$  0.015 &  0.390 $\pm$  0.012 \\
S0-9       &   14.4 &   2014.6 &    0.68 &      266.93 $\pm$   0.31 &     -629.04 $\pm$   0.41 &  8.718 $\pm$  0.055 & -5.873 $\pm$  0.056 & -0.002 $\pm$  0.009 &  0.005 $\pm$  0.021 \\
S0-13      &   13.4 &   2014.0 &    0.69 &      562.96 $\pm$   0.26 &     -398.55 $\pm$   0.23 &  1.711 $\pm$  0.037 &  2.893 $\pm$  0.038 & -0.000 $\pm$  0.013 &  0.000 $\pm$  0.009 \\
S0-12      &   14.4 &   2014.9 &    0.70 &     -546.79 $\pm$   0.25 &      430.42 $\pm$   0.24 &  1.127 $\pm$  0.040 &  3.016 $\pm$  0.041 &  0.070 $\pm$  0.013 & -0.055 $\pm$  0.010 \\
S0-14      &   13.8 &   2014.3 &    0.80 &     -746.13 $\pm$   0.23 &     -293.93 $\pm$   0.29 &  2.411 $\pm$  0.034 & -1.705 $\pm$  0.055 &  0.000 $\pm$  0.011 &  0.000 $\pm$  0.005 \\
\multicolumn{2}{l}{\ldots} \\
\multicolumn{2}{l}{Drop IRS15NE} \\
S0-6       &   14.2 &   2014.3 &    0.35 &       -1.65 $\pm$   0.27 &     -345.73 $\pm$   0.35 & -5.199 $\pm$  0.053 &  2.812 $\pm$  0.046 &  0.000 $\pm$  0.000 &  0.000 $\pm$  0.020 \\
S0-7       &   15.2 &   2015.0 &    0.55 &      541.90 $\pm$   0.30 &      102.55 $\pm$   0.34 &  5.412 $\pm$  0.044 &  0.395 $\pm$  0.073 & -0.088 $\pm$  0.019 & -0.017 $\pm$  0.004 \\
S0-62      &   15.6 &   2015.5 &    0.58 &      137.09 $\pm$   0.42 &     -563.82 $\pm$   0.49 & -5.543 $\pm$  0.090 & -4.518 $\pm$  0.080 & -0.014 $\pm$  0.008 &  0.059 $\pm$  0.033 \\
S0-4       &   14.4 &   2013.5 &    0.60 &      475.78 $\pm$   0.33 &     -368.31 $\pm$   0.35 &  6.833 $\pm$  0.055 & -9.179 $\pm$  0.063 & -0.510 $\pm$  0.014 &  0.395 $\pm$  0.011 \\
S0-9       &   14.4 &   2014.6 &    0.68 &      266.14 $\pm$   0.31 &     -627.59 $\pm$   0.35 &  8.625 $\pm$  0.057 & -5.859 $\pm$  0.049 & -0.002 $\pm$  0.008 &  0.006 $\pm$  0.018 \\
S0-13      &   13.4 &   2014.0 &    0.69 &      562.74 $\pm$   0.20 &     -397.72 $\pm$   0.19 &  1.612 $\pm$  0.030 &  2.908 $\pm$  0.034 & -0.000 $\pm$  0.009 &  0.000 $\pm$  0.007 \\
S0-12      &   14.4 &   2014.8 &    0.70 &     -546.98 $\pm$   0.23 &      431.31 $\pm$   0.21 &  1.023 $\pm$  0.037 &  3.056 $\pm$  0.036 &  0.066 $\pm$  0.012 & -0.052 $\pm$  0.009 \\
S0-14      &   13.8 &   2014.2 &    0.80 &     -746.47 $\pm$   0.25 &     -292.61 $\pm$   0.27 &  2.300 $\pm$  0.036 & -1.675 $\pm$  0.051 &  0.000 $\pm$  0.013 &  0.000 $\pm$  0.005 \\
\multicolumn{2}{l}{\ldots} \\
\multicolumn{2}{l}{Drop IRS17} \\
S0-6       &   14.2 &   2014.2 &    0.35 &       -1.23 $\pm$   0.28 &     -346.56 $\pm$   0.38 & -5.175 $\pm$  0.054 &  2.814 $\pm$  0.049 &  0.000 $\pm$  0.000 &  0.000 $\pm$  0.021 \\
S0-7       &   15.2 &   2015.0 &    0.55 &      541.55 $\pm$   0.29 &      101.96 $\pm$   0.38 &  5.445 $\pm$  0.043 &  0.393 $\pm$  0.082 & -0.088 $\pm$  0.018 & -0.017 $\pm$  0.003 \\
S0-62      &   15.6 &   2015.5 &    0.58 &      137.19 $\pm$   0.42 &     -564.14 $\pm$   0.50 & -5.519 $\pm$  0.088 & -4.528 $\pm$  0.081 & -0.010 $\pm$  0.008 &  0.043 $\pm$  0.034 \\
S0-4       &   14.4 &   2013.4 &    0.60 &      474.92 $\pm$   0.33 &     -367.84 $\pm$   0.35 &  6.923 $\pm$  0.056 & -9.219 $\pm$  0.064 & -0.507 $\pm$  0.014 &  0.393 $\pm$  0.011 \\
S0-9       &   14.4 &   2014.5 &    0.68 &      265.26 $\pm$   0.33 &     -627.48 $\pm$   0.39 &  8.646 $\pm$  0.058 & -5.871 $\pm$  0.054 & -0.000 $\pm$  0.008 &  0.001 $\pm$  0.020 \\
S0-13      &   13.4 &   2013.8 &    0.69 &      562.51 $\pm$   0.23 &     -398.60 $\pm$   0.21 &  1.641 $\pm$  0.034 &  2.912 $\pm$  0.036 & -0.000 $\pm$  0.011 &  0.000 $\pm$  0.008 \\
S0-12      &   14.4 &   2014.7 &    0.70 &     -547.16 $\pm$   0.24 &      430.41 $\pm$   0.22 &  1.049 $\pm$  0.038 &  3.057 $\pm$  0.038 &  0.072 $\pm$  0.012 & -0.057 $\pm$  0.010 \\
S0-14      &   13.8 &   2014.0 &    0.80 &     -746.82 $\pm$   0.23 &     -293.02 $\pm$   0.29 &  2.331 $\pm$  0.033 & -1.672 $\pm$  0.054 &  0.000 $\pm$  0.011 &  0.000 $\pm$  0.004 \\
\multicolumn{2}{l}{\ldots} \\
\multicolumn{2}{l}{Drop IRS28E} \\
S0-6       &   14.2 &   2014.2 &    0.35 &       -1.16 $\pm$   0.28 &     -346.57 $\pm$   0.36 & -5.195 $\pm$  0.055 &  2.801 $\pm$  0.046 &  0.000 $\pm$  0.000 &  0.000 $\pm$  0.020 \\
S0-7       &   15.2 &   2015.0 &    0.55 &      541.55 $\pm$   0.27 &      101.92 $\pm$   0.36 &  5.427 $\pm$  0.040 &  0.377 $\pm$  0.077 & -0.084 $\pm$  0.017 & -0.016 $\pm$  0.003 \\
S0-62      &   15.6 &   2015.5 &    0.58 &      137.30 $\pm$   0.43 &     -564.23 $\pm$   0.50 & -5.537 $\pm$  0.091 & -4.536 $\pm$  0.081 & -0.013 $\pm$  0.008 &  0.054 $\pm$  0.034 \\
S0-4       &   14.4 &   2013.4 &    0.60 &      475.06 $\pm$   0.34 &     -367.89 $\pm$   0.36 &  6.900 $\pm$  0.057 & -9.237 $\pm$  0.065 & -0.510 $\pm$  0.014 &  0.395 $\pm$  0.011 \\
S0-9       &   14.4 &   2014.4 &    0.68 &      265.21 $\pm$   0.32 &     -627.48 $\pm$   0.37 &  8.625 $\pm$  0.057 & -5.880 $\pm$  0.051 & -0.002 $\pm$  0.008 &  0.005 $\pm$  0.019 \\
S0-13      &   13.4 &   2013.8 &    0.69 &      562.59 $\pm$   0.22 &     -398.60 $\pm$   0.21 &  1.620 $\pm$  0.032 &  2.896 $\pm$  0.035 & -0.000 $\pm$  0.010 &  0.000 $\pm$  0.007 \\
S0-12      &   14.4 &   2014.7 &    0.70 &     -547.08 $\pm$   0.23 &      430.38 $\pm$   0.21 &  1.032 $\pm$  0.037 &  3.045 $\pm$  0.036 &  0.070 $\pm$  0.012 & -0.055 $\pm$  0.009 \\
S0-14      &   13.8 &   2014.0 &    0.80 &     -746.75 $\pm$   0.23 &     -293.01 $\pm$   0.27 &  2.314 $\pm$  0.033 & -1.684 $\pm$  0.052 &  0.000 $\pm$  0.011 &  0.000 $\pm$  0.004 \\
\multicolumn{2}{l}{\ldots} \\
\enddata
\tablecomments{Many of the acceleration measurements are $0.000$.  Acceleration values are estimated using constrained fits, as described in Section~\ref{sec:ref_frame_acceleration}.  }
\tablecomments{Table~\ref{table:absolute_refs} is published in its entirety in the machine-readable format. A portion is shown here for guidance regarding its form and content.}

\end{deluxetable*}
% long version Tables/appendix_table_dom.tex
% short version Tables/appendix_table_dom_short.tex
% on urania     
%/Users/shokosakai/Research/MyPapers/referenceframepaper/table2_dom.py 
% files are table2_no*.tex

\bibliography{refpaper_bib}

\end{document}